\documentclass[onecolumn,preprintnumbers,aps,superscriptaddress,nofootinbib,prd]{revtex4-2}

\usepackage{amsmath,amssymb,nccmath,graphicx,color,hyperref,slashed,scalefnt}
\definecolor{darkblue}{rgb}{0.0,0.0,0.7}
\definecolor{nicered}{rgb}{0.7,0.1,0.1}
\definecolor{nicegreen}{rgb}{0.0,0.4,0.0}
\hypersetup{colorlinks,citecolor=nicegreen,linkcolor=nicered,urlcolor=nicered}
\graphicspath{ {fig/} }
\DeclareMathOperator{\tr}{Tr}
\newcommand{\ep}{\epsilon}
\newcommand{\coupl}[1]{\textcolor{darkblue}{#1}}
\newcommand{\CS}{\textcolor{darkblue}}
\newcommand{\pole}[1]{\textcolor{darkblue}{#1}}
\newcommand{\code}[1]{\texttt{#1}}
\graphicspath{ {figures/} }

\allowdisplaybreaks[1]   

\begin{document}

\preprint{P3H-26-103, TTP26-048}

\title{Axial-vector quark form factor in four-loop QCD}

\author{Amlan Chakraborty}
\affiliation{
Tif Lab, Dipartimento di Fisica, Università di Milano\\
Via Celoria 16, I-20133 Milano, Italy}

\affiliation{
Institut f\"ur Theoretische Physik, Universit\"at Regensburg,\\
93040 Regensburg, Germany}

\author{Andreas von Manteuffel}
\affiliation{
Institut f\"ur Theoretische Physik, Universit\"at Regensburg,\\
93040 Regensburg, Germany}

\author{Matthias Steinhauser}
\affiliation{
Institut f{\"u}r Theoretische Teilchenphysik, Karlsruhe Institute of Technology (KIT),\\
Wolfgang-Gaede-Stra\ss{}e 1, 76131 Karlsruhe, Germany}

\begin{abstract}\noindent
We compute the massless four-loop QCD corrections to the quark form
factor of the axial-vector current. Special emphasis is put on the
pure-singlet contributions, which we compute using Larin's prescription
for $\gamma_5$ together with the corresponding ultraviolet renormalization.
As a check, we also compute the renormalized non-singlet contributions
in this framework and reproduce the known result for the vector
quark form factor.
\end{abstract}

\maketitle



\section{Introduction} 
\label{sec::intro}

Form factors are fundamental quantities in any quantum field theory.
In the simplest cases, they can be constructed as matrix elements of a current operator between the vacuum and a state of two massless partons.
Famous examples
are photon-quark-antiquark or Higgs-gluon-gluon form factors which constitute
virtual QCD corrections to phenomenologically important processes like
Drell--Yan or Higgs-boson production.

These basic quark and gluon form factors have been calculated up to four-loop order in massless QCD. Two-loop
corrections were computed almost forty years ago~\cite{Kramer:1986sg,Matsuura:1987wt,Matsuura:1988sm,Gehrmann:2005pd}, and
three-loop corrections are known from
Refs.~\cite{Baikov:2009bg,Gehrmann:2010ue,Lee:2010ik,Gehrmann:2010tu,vonManteuffel:2015gxa,Gehrmann:2021ahy,Chen:2021rft,Fael:2023zqr}.
In the past ten years, several groups have contributed to the calculation of
four-loop corrections to the form factors.  Step by step, various partial
results became
available~\cite{Henn:2016men,Henn:2016wlm,vonManteuffel:2016xki,Lee:2017mip,Lee:2019zop,vonManteuffel:2019gpr,vonManteuffel:2019wbj,vonManteuffel:2020vjv,Lee:2021uqq}.
However, none of these subsets included the most complicated non-planar
integral families, whose computation became possible only in a joint effort of two groups. The complete
analytical evaluation of the quark and gluon form factors in four-loop QCD was
presented in~\cite{Lee:2022nhh}.
The counterpart in $\mathcal{N}=4$ SYM theory, the Sudakov form factor, was calculated to four loops in~\cite{Lee:2021lkc}.
The four-loop corrections to the Higgs-boson bottom-quark vertex within massless QCD were evaluated in~\cite{Chakraborty:2022yan}.  In
Ref.~\cite{Lee:2023dtc} the computation of the four-loop master integrals is
described in detail.

\begin{figure}[t]
\centering
\def\figheight{0.21\linewidth}
\includegraphics[height=\figheight]{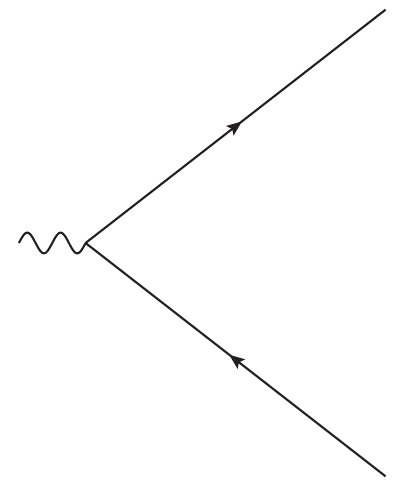}\quad
\includegraphics[height=\figheight]{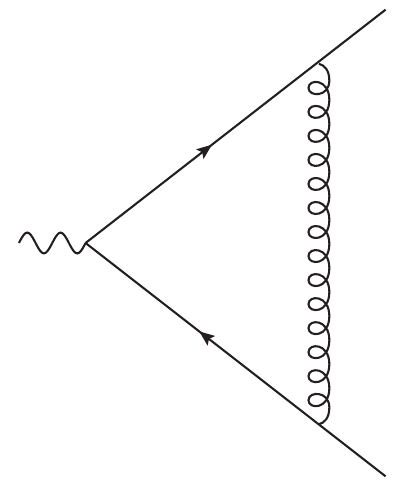}\quad
\includegraphics[height=\figheight]{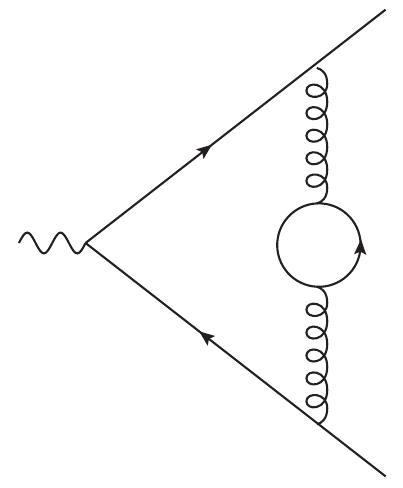}\quad
\includegraphics[height=\figheight]{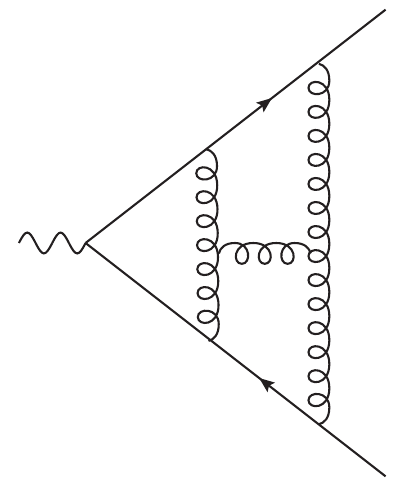}\quad
\includegraphics[height=\figheight]{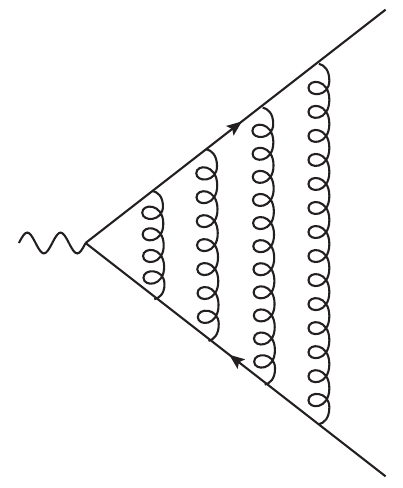}\\[1ex]
\includegraphics[height=\figheight]{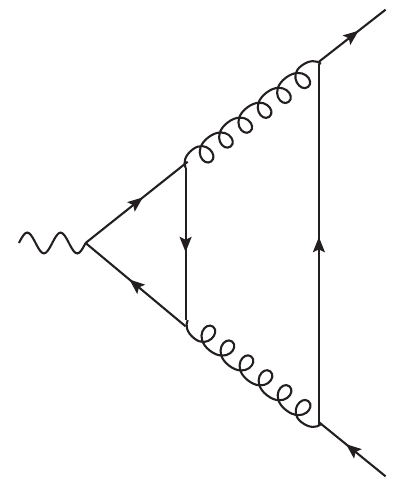}\quad
\includegraphics[height=\figheight]{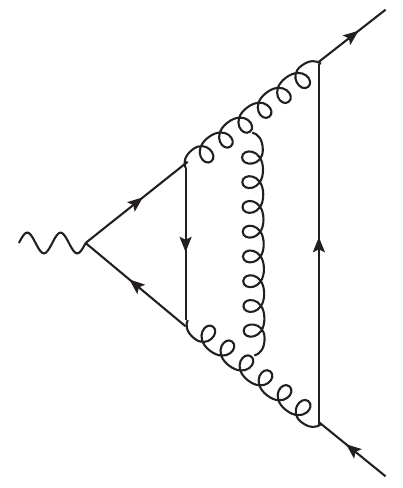}\quad
\includegraphics[height=\figheight]{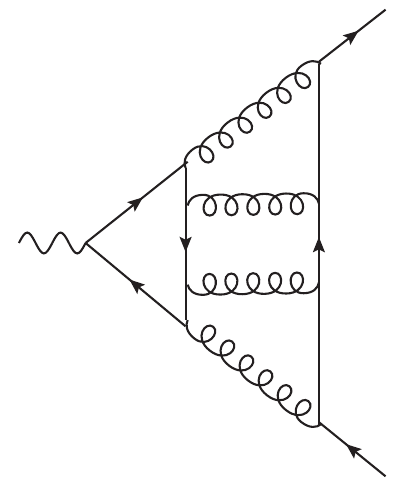}
\caption{Non-singlet (top) and pure-singlet (bottom) Feynman diagrams contributing to the axial-vector quark form factor up to four loops. Solid
   and curly lines correspond to fermions and gluons, respectively.
  The wavy line denotes the external axial-vector current.
  Both planar and non-planar diagrams contribute.}
  \label{fig::diags}
\end{figure}

The four-loop corrections to the quark form factor mentioned above were calculated for an external vector coupling.
In order to obtain, e.g., the virtual corrections to $Z$-boson production in quark-antiquark annihilation, one also needs to consider an axial-vector coupling to the quarks.
The proper renormalization of the axial-vector current requires distinguishing between different types of contributions in flavor space.
One splits the corresponding Feynman diagrams into non-singlet and pure-singlet contributions, depending on the coupling of the external current.
For non-singlet diagrams, the external current couples to the open quark line of the external quark.
For pure-singlet diagrams, the external current couples to a closed quark loop.
In Fig.~\ref{fig::diags} we show non-singlet and pure-singlet Feynman diagrams up to four-loop order.
Pure-singlet diagrams appear first at two loops.

The presence of the Dirac $\gamma_5$ matrix complicates the calculation of the axial-vector form factor, since its fully consistent treatment in dimensional regularization is subtle.
Non-singlet diagrams with an external axial-vector current can be computed with an anti-commuting $\gamma_5$. This property is used to move
$\gamma_5$ to one end of the open quark line and thus the axial-vector form factor corrections are identical to those for the vector form factor. This is different for the pure-singlet contributions where $\gamma_5$ appears in a closed quark loop and a consistent treatment of $\gamma_5$ in $d=4-2\ep$ dimensions is
necessary.
A widely used prescription for $\gamma_5$, together with the corresponding renormalization of the axial current, was put forward by Larin~\cite{Larin:1993tq}.
Since in this scheme $\gamma_5$ is not anti-commuting, the axial Ward identities are violated and have to be restored by finite renormalization.
The corresponding renormalization constants for the non-singlet and
singlet axial currents are known to three-loop
order~\cite{Larin:1991tj,Larin:1993tq,Ahmed:2021spj} and have been
extended to four loops in Ref.~\cite{Chen:2021gxv}.

In this work, we calculate the complete axial-vector quark form factor in four-loop massless QCD.
The calculation is performed in Larin's scheme and takes symmetry-restoring counterterms into account.
For the first time, we provide the pure-singlet contribution to the axial-vector quark form factor at four loops, extending the
calculation of Ref.~\cite{Gehrmann:2021ahy} by one order in perturbation
theory. 
In the same framework, we also compute the non-singlet contribution to the
axial-vector form factor up to four loops.
By comparing this result to the known vector form factor~\cite{Lee:2022nhh},
we provide a non-trivial consistency check.

To achieve anomaly cancellation within the Standard Model, it is necessary, for the pure singlet contribution, to sum over all contributions within a family. Consequently, for applications involving $Z$-boson production with five light flavors, the massless pure singlet contribution must be supplemented by the contribution from the top quark.
In the heavy-top limit, the leading effect can be included
through the Wilson coefficient of the effective axial current; it does
not decouple because of the axial anomaly~\cite{Chetyrkin:1993hk,Chetyrkin:1993jm,Chen:2021rft}.
Our result supplies the massless four-loop ingredient for this construction.

The remainder of this paper is organized as follows.  In
Section~\ref{sec::FF}, we define the axial-vector form factor and its
decomposition into non-singlet and pure-singlet contributions, and we
introduce our treatment of $\gamma_5$. In Section~\ref{sec::renorm} we
discuss the ultraviolet renormalization and the infrared subtraction of the
form factors. In Section~\ref{sec::tech} we comment on some technical aspects. In particular, we mention improvements which were necessary due to larger intermediate expressions resulting from our prescription
of $\gamma_5$.
In Section~\ref{sec::results} we present our results and in Section~\ref{sec::conclusion} our conclusions.


\section{\label{sec::FF}Axial-vector form factor}

We consider massless QCD with $n_f$ light quark flavors and the coupling of an
axial-vector ($\mathrm{a}$) current to a massless quark-antiquark pair.
Denoting the coupling to quark flavor $j$ by $a_j$, the current is given by
\begin{equation}
  J_\mu^\mathrm{a} = \sum_{j=1}^{n_f} a_j \,\bar{\psi}_j\gamma_\mu\gamma_5\psi_j\,.
  \label{eq::current}
\end{equation}
Here, quark and anti-quark color indices are suppressed with the understanding that they are set equal and summed, such that the current becomes a gauge-invariant operator.
The form factor is obtained from the corresponding vertex function
$\Gamma^{\mathrm{a}\,\mu}_i$ for external quarks of flavor $i$ by the projection
\begin{equation}\label{eq::proj}
  F^\mathrm{a}_i(q^2) =
     -\frac{1}{4(1+\ep)(1-\ep)(1-2\ep)(1-2\ep/3)N_F q^2} \tr
     \left( \slashed{q}_2 \Gamma^{\mathrm{a}\,\mu}_i \slashed{q}_1 \gamma_\mu\gamma_5 \right)\,,
\end{equation}
where the trace is over Dirac and color indices.
The dimension of the fundamental representation (F) of the gauge group is denoted by $N_F$, which is equal to $N_c$  for $SU(N_c)$.
We employ conventional dimensional regularization and use
$\ep=(4-d)/2$, where $d$ is the space-time dimension. 
The outgoing
momentum of the external current is $q=q_1+q_2$, where $q_1$ and $q_2$ are the
incoming momenta of the quark and anti-quark.  We have $q_1^2=q_2^2=0$ and
$q^2\not=0$.
The overall normalization of our projector is chosen such that, with Larin's prescription for $\gamma_5$ described below, the form factor is 1 for the tree-level expression $\Gamma^{\mathrm{a}\,\mu}_i = a_i \gamma^\mu \gamma_5$ with $a_i=1$.
We note that, after UV and IR subtractions, the specific higher-order terms in $\ep$ used for the normalization of the projector in Eq.~\eqref{eq::proj} do not matter for the $\ep^0$ term of the finite remainder of the form factor.

As already mentioned in the introduction, the Feynman diagrams contributing to the vertex function fall into two
classes, see Fig.~\ref{fig::diags}. In non-singlet diagrams, the current
couples to the open quark line which connects the external quark and
anti-quark; they contribute only if the flavor $j$ of the current coincides
with the flavor $i$ of the external quarks. In pure-singlet diagrams, the
current couples to a closed loop of quark flavor $j$, which is connected to the
external quarks only via gluons and thus independent of $i$.
Moreover, for massless quark loops, the pure-singlet diagrams depend on $j$ only through the coupling $a_j$.
We denote the non-singlet and pure-singlet contributions by $F_\mathrm{ns}$ and
$F_\mathrm{ps}$, respectively, and decompose
\begin{equation}
  F^\mathrm{a}_i = a_i\, F_\mathrm{ns} + \Big(\sum_{j=1}^{n_f} a_j\Big) F_\mathrm{ps}
  \,.
  \label{eq::Fdecomp}
\end{equation}
Our conventions are such that $F_\mathrm{ns}$ is 1 at tree level and
$F_\mathrm{ps}$ is normalized to a single quark flavor
coupling to the external current, which corresponds to $N_{F,J}=1$ in
Ref.~\cite{Gehrmann:2021ahy}. Pure-singlet diagrams appear for the first
time at two loops, i.e., $F_\mathrm{ps}={\cal O}(a_s^2)$.
For the ultraviolet renormalization it is convenient to consider two
flavor combinations of the current: non-singlet currents with
$\sum_j a_j=0$ and the flavor-singlet current with $a_j=1$ for all $j$.
According to Eq.~(\ref{eq::Fdecomp}), the corresponding form factors are
$F_\mathrm{ns}$ and the singlet form factor
\begin{equation}\label{eq::Fs}
  F_\mathrm{s} = F_\mathrm{ns} + n_f F_\mathrm{ps}
  \,,
\end{equation}
respectively (see also Refs.~\cite{Larin:1993tq,Gehrmann:2021ahy}).

We use the prescription of Ref.~\cite{Larin:1993tq} to define $\gamma_5$ in
$d$ dimensions for both the non-singlet and the pure-singlet contributions
and perform both in the Feynman rule for the current and in the
projector the replacement
\begin{equation}\label{eq::gamma5}
  \gamma^\mu\gamma^5 \to \frac{\mathrm{i}}{3!} \,\varepsilon^{\mu\nu\rho\sigma} \gamma_{\nu}\gamma_\rho\gamma_{\sigma}
  \,.
\end{equation}
After applying the projectors we obtain
products of two $\varepsilon$ tensors which we replace by
\begin{equation}
  \varepsilon_{\alpha_1\alpha_2\alpha_3\alpha_4}
  \varepsilon_{\beta_1\beta_2\beta_3\beta_4}
  = -\det\big(g_{\alpha_i\beta_j}\big)
  \,,
\end{equation}
where the minus sign arises from the Minkowski metric.
The determinant on the right-hand side of this equation is interpreted in
$d=4-2\ep$ dimensions.


\section{\label{sec::renorm}UV renormalization and IR subtraction}

For the ultraviolet renormalization, we express the bare coupling
constant $a_{s,0}\equiv \alpha_{s,0}/(4 \pi) \equiv g_{s,0}^2/(16\pi^2)$ in terms of the renormalized $\overline{\mathrm{MS}}$
coupling $a_s$ via
\begin{equation}\label{eq::adef}
S_\ep\, \mu_0^{2\ep}\, a_{s,0}
= Z_a\, \mu^{2\ep}\, a_s \, ,
\end{equation}
where $S_\ep = (4\pi)^\ep e^{-\ep\gamma_E}$,
$\mu_0$ is the 't~Hooft scale of dimensional regularization,
and $\mu$ is the renormalization scale.
The four-loop expression for $Z_a$ can be found, e.g., in Ref.~\cite{Chakraborty:2022yan} and in the ancillary files to this paper.

The renormalization of the axial-vector current differs for the non-singlet and the singlet case.
The renormalized form factors are obtained as
\begin{equation}\label{eq::FnsFsREN}
\begin{aligned}[b]
  F^\mathrm{ren}_\mathrm{ns} &= Z_\mathrm{ns}\,
  F_\mathrm{ns}
  \,,\\
  F^\mathrm{ren}_\mathrm{s} &= Z_\mathrm{s}\,
  F_\mathrm{s}
  \,,
\end{aligned}
\end{equation}
from the bare form factors $F_\mathrm{ns}$ and $F_\mathrm{s}$, where the bare coupling $a_{s,0}$ is expressed in terms of the renormalized coupling $a_s$ through Eq.~\eqref{eq::adef}.
Both renormalization constants are written as
\begin{equation}\label{eq::ZnsZps}
\begin{aligned}[b]
  Z_\mathrm{ns} &= Z_\mathrm{ns}^\mathrm{f}\, Z_\mathrm{ns}^{\overline{\mathrm{MS}}}
  \,,\\
  Z_\mathrm{s} &= Z_\mathrm{s}^\mathrm{f}\, Z_\mathrm{s}^{\overline{\mathrm{MS}}}
  \,,
\end{aligned}
\end{equation}
where the $\overline{\mathrm{MS}}$ factors $Z_\mathrm{ns}^{\overline{\mathrm{MS}}}$ and
$Z_\mathrm{s}^{\overline{\mathrm{MS}}}$ consist of pure poles in $\ep$ and
are expressed in terms of the renormalized coupling $a_s$.
For an anti-commuting $\gamma_5$, the non-singlet axial-vector current
would, like the vector current, not be renormalized. In Larin's scheme,
however, $Z_\mathrm{ns}^{\overline{\mathrm{MS}}}$ differs from one starting from
${\cal O}(a_s^2)$, and the finite renormalization constant
$Z_\mathrm{ns}^\mathrm{f}$ is needed to restore the axial Ward identity, such
that $F^\mathrm{ren}_\mathrm{ns}$ coincides with the vector form
factor~\cite{Larin:1991tj,Larin:1993tq}. The singlet current, on the other
hand, is not conserved due to the axial anomaly and acquires a non-vanishing
anomalous dimension starting from ${\cal O}(a_s^2)$. In this case,
$Z_\mathrm{s}^\mathrm{f}$ is fixed by requiring that the operator relation of the
axial anomaly holds in its one-loop form~\cite{Larin:1993tq,Ahmed:2021spj}.
The finite renormalization constants $Z_\mathrm{ns}^\mathrm{f}$ and
$Z_\mathrm{s}^\mathrm{f}$ do not depend on $\ep$.
The four-loop expressions for all four renormalization constants on the right-hand side of
Eq.~(\ref{eq::ZnsZps}) were calculated in Ref.~\cite{Chen:2021gxv}.
For convenience, we list the explicit results in
Appendix~\ref{app::Z}.

Requiring the renormalized pure-singlet form factor
 $F^\mathrm{ren}_\mathrm{ps}$ to fulfill
\begin{equation}
F^\mathrm{ren}_\mathrm{s} = 
F^\mathrm{ren}_\mathrm{ns} + n_f F^\mathrm{ren}_\mathrm{ps}\,,
\end{equation}
in line with the corresponding relation
for the bare form factors in Eq.~\eqref{eq::Fs},
and inserting Eqs.~\eqref{eq::Fs} and \eqref{eq::FnsFsREN} gives
\begin{equation}\label{eq::FpsREN}
  F^\mathrm{ren}_\mathrm{ps} =
  Z_\mathrm{s} F_\mathrm{ps} + \frac{Z_\mathrm{s}-Z_\mathrm{ns}}{n_f} F_\mathrm{ns}
  \,.
\end{equation}
In particular, the renormalization of the pure-singlet
form factor requires contributions from both the bare
pure-singlet and the bare non-singlet form factor.
However, the latter is required only to two orders lower in $a_s$ than the former, since $Z_\mathrm{s}-Z_\mathrm{ns}$ starts at $\mathcal{O}(a_s^2)$, see Appendix~\ref{app::Z}.

After ultraviolet renormalization, the form factors still contain infrared
poles. Their structure is well understood in the literature~\cite{Becher:2009cu,Gardi:2009qi}: they are essentially determined by the cusp and collinear anomalous dimensions.
The latter are known to four-loop order from Refs.~\cite{Henn:2019swt,vonManteuffel:2020vjv} and \cite{vonManteuffel:2020vjv,Agarwal:2021zft}, respectively.
Specifically, the infrared poles can be
subtracted by a $Z$ factor, in analogy to the renormalization
of ultraviolet poles.
This factor depends only on the external quarks and is
therefore the same for the non-singlet and singlet form factors and
thus also for the pure-singlet one. We define
\begin{equation}\label{eq::IRsub}
\begin{aligned}[b]
  F^\mathrm{fin}_\mathrm{ns} &= Z_q^{-1} F^\mathrm{ren}_\mathrm{ns}\,,\\
  F^\mathrm{fin}_\mathrm{ps} &= Z_q^{-1} F^\mathrm{ren}_\mathrm{ps}
  \,.
\end{aligned}
\end{equation}
The construction of the four-loop expression for $Z_q$ is detailed in \cite{Chakraborty:2022yan}, and we also include the explicit expression in the ancillary files to this paper.
While in the non-singlet case, $Z_q$ is needed to the same order in $a_s$ as the bare form factor, in the pure-singlet case, $Z_q$ is needed to two orders in $a_s$ lower than the bare form factor.

The main goal of this paper is the calculation of the four-loop result for $F^\mathrm{ren}_\mathrm{ps}$, which requires the four-loop expression for $F_\mathrm{ps}$ and the two-loop expression for $F_\mathrm{ns}$.
Since the
renormalization constants and the infrared subtraction introduce poles in $\ep$, the lower-loop bare form factors are required
to higher orders in $\ep$.
Note that it is important to compute
$F_\mathrm{ns}$ with the same prescription for
$\gamma_5$ as $F_\mathrm{ps}$: in Larin's scheme it
differs from the bare vector form factor, and this difference is
compensated only in combination with the corresponding renormalization
constants.
As a cross-check, we decided to calculate $F^\mathrm{ren}_\mathrm{ns}$ also to four loops and verify that it agrees with the known result for the vector form factor.


\section{\label{sec::tech}Computational setup}

To calculate the bare form factors, we use a standard workflow.
We generate the Feynman diagrams with \code{qgraf}~\cite{Nogueira:1991ex} and map the loop momenta to match the integral families defined in Ref.~\cite{Lee:2023dtc} with the program \code{Reduze\;2}~\cite{vonManteuffel:2012np}.
In \code{FORM}~\cite{Kuipers:2012rf,Davies:2026cci}, we insert Feynman rules, apply the projector~\eqref{eq::proj},
evaluate the color algebra with the package \code{Color.h}~\cite{vanRitbergen:1998pn},
contract Lorentz indices and perform Dirac algebra.
For the QCD gauge parameter we use Feynman gauge.

The calculation of the four-loop axial-vector form factor is more
challenging than the vector and scalar cases, which is due to the
treatment of $\gamma_5$.
As detailed in Section~\ref{sec::FF}, we adopt the $\gamma_5$ prescription of Ref.~\cite{Larin:1993tq}.
In our calculation, this prescription leads to long Dirac traces, sometimes
involving up to 22 gamma matrices. These generate large intermediate
expressions of hundreds of gigabytes or even terabytes.
The treatment of the epsilon tensor
and $d$-dimensional gamma matrices follows the procedure described
in the same reference. The antisymmetry of the epsilon tensor eliminates many terms
or allows them to combine, reducing the number of independent
contractions. Nevertheless, traces with more than twenty gamma
matrices still appear. To handle these efficiently, we developed custom \code{FORM} routines that recursively reduce Dirac traces using Clifford-algebra identities and explicit contraction patterns. In practice, this is applied diagram by diagram.
We extract each distinct Dirac trace from the expression and evaluate it
separately with our trace-reduction code. The simplified result is then
substituted back into the original expression before the next trace is
processed.
By avoiding the generation of one very large intermediate file containing all expanded traces at once, this substantially reduces both memory usage and runtime.

Once the traces are taken, the amplitude is expressed in terms of scalar
integrals which are reduced to master integrals using integration-by-parts
(IBP) identities. For the calculation at hand we can use the IBP tables
computed in Ref.~\cite{vonManteuffel:2020vjv}.
The axial-vector calculation requires additional integral extractions
from these tables, including numerator-degree-five integrals in
12-propagator sectors, but no new reduction sectors. 
To control intermediate expression growth, we apply the IBP relations
sector by sector and simplify the result after each set of substitutions.
Even with this staged calculation, intermediate expressions can reach
multi-terabyte sizes.

The first round of IBP reductions selects master integrals based on a generic integral ordering, resulting in a non-canonical basis.
The coefficients in these reduction identities are sizable rational functions in $d$, that have complicated denominator factors.
To simplify the reduced amplitude, we decomposed the rational coefficients into partial fractions with a Mathematica routine based on \code{MultivariateApart}~\cite{Heller:2021qkz}.
We group terms by their denominators, and perform a partial fraction decomposition for each group separately.
We then sum the resulting expressions and perform a final partial fraction decomposition of the full sum.
This routine was applied after insertion of each set of IBP reductions to keep the resulting expression sizes manageable.

The final results for the $\ep$-expanded bare form factors are obtained after insertion
of the solutions for the master integrals.
Following the setup described in Section~\ref{sec::renorm}, we perform the UV renormalization
and IR subtraction to obtain the finite remainders of the form factors.


\section{\label{sec::results}Results}

The genuine results of this paper are the bare pure-singlet and non-singlet
axial-vector form factors up to four loops.
We define their perturbative expansion  in terms of the bare strong coupling constant $a_{s,0}$ as
\begin{equation}\label{eq::FbarePert}
\begin{aligned}[b]
    F_\mathrm{ps} &= 
          \sum_{n\ge2} 
         a_{s,0}^n
          \left(\frac{4\pi}{e^{\gamma_E}}\right)^{n\ep}\!
          \left(\frac{\mu_0^2}{-q^2-i0} \right)^{n\ep}
          F^{(n)}_\mathrm{ps}\,,\\
  F_\mathrm{ns} &= 1 +
          \sum_{n\ge1} 
          a_{s,0}^n
          \left(\frac{4\pi}{e^{\gamma_E}}\right)^{n\ep}\!
          \left(\frac{\mu_0^2}{-q^2-i0} \right)^{n\ep}
          F^{(n)}_\mathrm{ns}\,,
\end{aligned}
\end{equation}
where $\gamma_E$ denotes Euler's constant.
Our results for the bare pure-singlet coefficients read
\begin{align}
F^{(2)}_\mathrm{ps} &= \CS{C_F}\biggl[ \pole{\frac{1}{\ep}}\Bigl( -3 \Bigr) + \Bigl( 4\zeta_2 - \frac{39}{2} \Bigr) + \pole{\ep}\Bigl( 4\zeta_3 + \frac{59}{3}\zeta_2 - \frac{345}{4} \Bigr) + \pole{\ep^2}\Bigl( 8\zeta_4 + \frac{146}{3}\zeta_3 + \frac{1469}{18}\zeta_2 - \frac{2579}{8} \Bigr) + \pole{\ep^3}\Bigl( 12\zeta_5 \notag\\
&- \frac{116}{3}\zeta_3\zeta_2 + \frac{913}{12}\zeta_4 + \frac{2323}{9}\zeta_3 + \frac{31121}{108}\zeta_2 - \frac{53051}{48} \Bigr) + \pole{\ep^4}\Bigl( -\frac{281}{4}\zeta_6 - \frac{116}{3}\zeta_3^2 + \frac{1066}{5}\zeta_5 - \frac{1738}{9}\zeta_3\zeta_2 \notag\\
&+ \frac{27655}{72}\zeta_4 + \frac{58207}{54}\zeta_3 + \frac{618017}{648}\zeta_2 - \frac{1038323}{288} \Bigr) \biggr]\,,
\label{eq::FpsBare2} \\
F^{(3)}_\mathrm{ps} &= \CS{C_F C_A}\biggl[ \pole{\frac{1}{\ep^2}}\Bigl( -\frac{44}{3} \Bigr) + \pole{\frac{1}{\ep}}\Bigl( \frac{88}{3}\zeta_2 - \frac{1396}{9} \Bigr) + \Bigl( -17\zeta_4 + \frac{196}{3}\zeta_3 + \frac{2068}{9}\zeta_2 - \frac{28019}{27} \Bigr) + \pole{\ep}\Bigl( -744\zeta_5 \notag\\
&- 156\zeta_3\zeta_2 + \frac{1231}{6}\zeta_4 + \frac{14545}{9}\zeta_3 + \frac{4027}{3}\zeta_2 - \frac{457429}{81} \Bigr) + \pole{\ep^2}\Bigl( -\frac{36267}{8}\zeta_6 - 1545\zeta_3^2 - 1115\zeta_5 - 1238\zeta_3\zeta_2 \notag\\
&+ \frac{55735}{18}\zeta_4 + \frac{225739}{18}\zeta_3 + \frac{548108}{81}\zeta_2 - \frac{13350733}{486} \Bigr) \biggr] + \CS{C_F^2}\biggl[ \pole{\frac{1}{\ep^3}}\Bigl( 6 \Bigr) + \pole{\frac{1}{\ep^2}}\Bigl( -8\zeta_2 + 48 \Bigr) + \pole{\frac{1}{\ep}}\Bigl( -8\zeta_3 - \frac{163}{3}\zeta_2 \notag\\
&+ 249 \Bigr) + \Bigl( -54\zeta_4 - \frac{298}{3}\zeta_3 - \frac{2360}{9}\zeta_2 + \frac{2081}{2} \Bigr) + \pole{\ep}\Bigl( -120\zeta_5 + 100\zeta_3\zeta_2 - \frac{2973}{8}\zeta_4 - \frac{5852}{9}\zeta_3 - \frac{52721}{54}\zeta_2 \notag\\
&+ \frac{45733}{12} \Bigr) + \pole{\ep^2}\Bigl( -\frac{601}{24}\zeta_6 + 256\zeta_3^2 - \frac{12938}{5}\zeta_5 + \frac{1559}{3}\zeta_3\zeta_2 - 1886\zeta_4 - \frac{61627}{27}\zeta_3 - \frac{958595}{324}\zeta_2 + \frac{915973}{72} \Bigr) \biggr] \notag\\
&+ \CS{C_F\, n_f}\biggl[ \pole{\frac{1}{\ep^2}}\Bigl( \frac{8}{3} \Bigr) + \pole{\frac{1}{\ep}}\Bigl( -\frac{16}{3}\zeta_2 + \frac{232}{9} \Bigr) + \Bigl( -\frac{16}{3}\zeta_3 - \frac{316}{9}\zeta_2 + \frac{4424}{27} \Bigr) + \pole{\ep}\Bigl( -\frac{116}{3}\zeta_4 - \frac{1120}{9}\zeta_3 - \frac{1636}{9}\zeta_2 \notag\\
&+ \frac{70120}{81} \Bigr) + \pole{\ep^2}\Bigl( -\frac{176}{3}\zeta_5 + 120\zeta_3\zeta_2 - \frac{6409}{18}\zeta_4 - \frac{2800}{3}\zeta_3 - \frac{67724}{81}\zeta_2 + \frac{1006472}{243} \Bigr) \biggr]\,,
\label{eq::FpsBare3} \\
F^{(4)}_\mathrm{ps} &= \CS{C_F C_A^2}\biggl[ \pole{\frac{1}{\ep^3}}\Bigl( -\frac{121}{2} \Bigr) + \pole{\frac{1}{\ep^2}}\Bigl( \frac{484}{3}\zeta_2 - \frac{10841}{12} \Bigr) + \pole{\frac{1}{\ep}}\Bigl( -187\zeta_4 + \frac{3773}{6}\zeta_3 + \frac{5339}{3}\zeta_2 - \frac{197579}{24} \Bigr) \notag\\
&+ \Bigl( -90\zeta_5\zeta_2 + 3\zeta_4\zeta_3 + \frac{8161}{24}\zeta_6 + \frac{464}{3}\zeta_3^2 - \frac{428929}{36}\zeta_5 - \frac{7217}{3}\zeta_3\zeta_2 + \frac{35681}{18}\zeta_4 + 21304\zeta_3 + \frac{248261}{18}\zeta_2 \notag\\
&- \frac{952757}{16} \Bigr) \biggr] + \CS{C_F^2 C_A}\biggl[ \pole{\frac{1}{\ep^4}}\Bigl( \frac{209}{6} \Bigr) + \pole{\frac{1}{\ep^3}}\Bigl( -69\zeta_2 + \frac{15035}{36} \Bigr) + \pole{\frac{1}{\ep^2}}\Bigl( 44\zeta_4 - 177\zeta_3 - \frac{3895}{6}\zeta_2 + \frac{665201}{216} \Bigr) \notag\\
&+ \pole{\frac{1}{\ep}}\Bigl( 1488\zeta_5 + 368\zeta_3\zeta_2 - \frac{5183}{6}\zeta_4 - \frac{69011}{18}\zeta_3 - \frac{148819}{36}\zeta_2 + \frac{23242427}{1296} \Bigr) + \Bigl( \frac{26767}{3}\zeta_6 + 2842\zeta_3^2 + \frac{12773}{3}\zeta_5 \notag\\
&+ \frac{11996}{3}\zeta_3\zeta_2 - \frac{412055}{36}\zeta_4 - \frac{3609641}{108}\zeta_3 - \frac{4596967}{216}\zeta_2 + \frac{705235433}{7776} \Bigr) \biggr] + \CS{C_F^3}\biggl[ \pole{\frac{1}{\ep^5}}\Bigl( -6 \Bigr) + \pole{\frac{1}{\ep^4}}\Bigl( 8\zeta_2 - 57 \Bigr) \notag\\
&+ \pole{\frac{1}{\ep^3}}\Bigl( 8\zeta_3 + \frac{208}{3}\zeta_2 - 339 \Bigr) + \pole{\frac{1}{\ep^2}}\Bigl( 92\zeta_4 + \frac{412}{3}\zeta_3 + \frac{3332}{9}\zeta_2 - \frac{6303}{4} \Bigr) + \pole{\frac{1}{\ep}}\Bigl( 216\zeta_5 - \frac{512}{3}\zeta_3\zeta_2 + \frac{2482}{3}\zeta_4 \notag\\
&+ \frac{9866}{9}\zeta_3 + \frac{37687}{27}\zeta_2 - \frac{74611}{12} \Bigr) + \Bigl( \frac{1616}{3}\zeta_6 - \frac{1160}{3}\zeta_3^2 + \frac{71792}{15}\zeta_5 - \frac{9280}{9}\zeta_3\zeta_2 + \frac{44315}{9}\zeta_4 + \frac{111028}{27}\zeta_3 \notag\\
&+ \frac{289808}{81}\zeta_2 - \frac{1035257}{48} \Bigr) \biggr] + \CS{\frac{d_F^{abcd} d_F^{abcd}}{N_F}}\biggl[ \Bigl( 608\zeta_6 + 64\zeta_3^2 - \frac{2900}{3}\zeta_5 + 832\zeta_3\zeta_2 + 192\zeta_4 - \frac{2668}{3}\zeta_3 - 160\zeta_2 \notag\\
&+ 16 \Bigr) \biggr] + \CS{C_F C_A\, n_f}\biggl[ \pole{\frac{1}{\ep^3}}\Bigl( 22 \Bigr) + \pole{\frac{1}{\ep^2}}\Bigl( -\frac{176}{3}\zeta_2 + \frac{922}{3} \Bigr) + \pole{\frac{1}{\ep}}\Bigl( 34\zeta_4 - \frac{323}{3}\zeta_3 - \frac{1712}{3}\zeta_2 + \frac{5361}{2} \Bigr) + \Bigl( \frac{6104}{3}\zeta_5 \notag\\
&+ \frac{1072}{3}\zeta_3\zeta_2 - \frac{1613}{2}\zeta_4 - \frac{82543}{18}\zeta_3 - \frac{35762}{9}\zeta_2 + \frac{2036719}{108} \Bigr) \biggr] + \CS{C_F^2\, n_f}\biggl[ \pole{\frac{1}{\ep^4}}\Bigl( -\frac{19}{3} \Bigr) + \pole{\frac{1}{\ep^3}}\Bigl( 12\zeta_2 - \frac{1273}{18} \Bigr) \notag\\
&+ \pole{\frac{1}{\ep^2}}\Bigl( 12\zeta_3 + \frac{302}{3}\zeta_2 - \frac{53125}{108} \Bigr) + \pole{\frac{1}{\ep}}\Bigl( 166\zeta_4 + \frac{2128}{9}\zeta_3 + \frac{5107}{9}\zeta_2 - \frac{1751653}{648} \Bigr) + \Bigl( \frac{940}{3}\zeta_5 - \frac{688}{3}\zeta_3\zeta_2 \notag\\
&+ 1476\zeta_4 + \frac{53630}{27}\zeta_3 + \frac{133111}{54}\zeta_2 - \frac{49838269}{3888} \Bigr) \biggr] + \CS{C_F\, n_f^2}\biggl[ \pole{\frac{1}{\ep^3}}\Bigl( -2 \Bigr) + \pole{\frac{1}{\ep^2}}\Bigl( \frac{16}{3}\zeta_2 - \frac{77}{3} \Bigr) + \pole{\frac{1}{\ep}}\Bigl( \frac{16}{3}\zeta_3 + 44\zeta_2 \notag\\
&- \frac{1273}{6} \Bigr) + \Bigl( \frac{752}{9}\zeta_4 + 204\zeta_3 + \frac{2410}{9}\zeta_2 - \frac{156037}{108} \Bigr) \biggr]\,,
\label{eq::FpsBare4}
\end{align}where $\zeta_n$ is Riemann's zeta function evaluated at $n$.
We have expressed our results in terms of invariants of a general
Lie algebra, which are listed in Appendix~\ref{app::Casimir}.
We provide the bare non-singlet coefficients in Appendix~\ref{app::FF}, since they
are too lengthy to be displayed here.
For the lower-loop coefficients of both form factors, we include also higher orders
in $\ep$ as required for the renormalization and infrared subtraction at four loops.
All coefficients can also be found in computer-readable form in the ancillary files to this paper.

After performing the ultraviolet renormalization and 
infrared subtraction as described in Section~\ref{sec::renorm},
we arrive at a finite result for $\ep \to 0$.
The cancellation of all poles is a non-trivial check of our bare form factor calculation
and the subtraction terms.
We define the perturbative expansion of the finite remainders of the form factors as
\begin{equation}\label{eq::FfinPert}
\begin{aligned}[b]
    \lim_{\ep \to 0} F^\mathrm{fin}_\mathrm{ps} &= 
          \sum_{n\ge2} 
          a_s^n 
          F^{\mathrm{fin}\,(n)}_\mathrm{ps}\,,\\
  \lim_{\ep \to 0} F^\mathrm{fin}_\mathrm{ns} &= 1 +
          \sum_{n\ge1} 
          a_s^n 
          F^{\mathrm{fin}\,(n)}_\mathrm{ns}\,.
\end{aligned}
\end{equation}
The finite remainder coefficients $F^{\mathrm{fin}\,(n)}_\mathrm{ns}$ and $F^{\mathrm{fin}\,(n)}_\mathrm{ps}$ depend on the logarithm 
\begin{equation}
L \equiv \log\left(\frac{-q^2-i0}{\mu^2}\right)
\,.
\end{equation}
This definition of $L$ is used in the ancillary files.
The expressions displayed below are evaluated at $L=0$.

We compared our result for the finite remainder of the non-singlet axial-vector form factor to the corresponding result for the vector form factor~\cite{Lee:2022nhh}.
The latter is most easily obtained through the finite quantity $C_q$ in Ref.~\cite{Chakraborty:2022yan} by setting $n_{q\gamma}\to 0$ to ignore couplings of the vector current to closed quark loops and $L\to 0$ to choose $\mu^2=-q^2$.
The comparison shows agreement between the two finite remainders, which
constitutes an important and highly non-trivial cross-check of our setup.
It shows the consistency of our calculation and the results for the
$Z$ factors $Z^{\overline{\mathrm{MS}}}_\mathrm{ns}$ and 
$Z^\mathrm{f}_\mathrm{ns}$ provided in the literature,
see Appendix~\ref{app::Z}.

Setting $\mu^2=-q^2$, our result for the finite pure-singlet form factor
up to order $a_s^4$ reads
\begin{align}
F^{\mathrm{fin}\,(2)}_\mathrm{ps} &= \CS{C_F}\Bigl[ 4\zeta_2 - 18 \Bigr]\,,
\label{eq::FpsFin2} \\
F^{\mathrm{fin}\,(3)}_\mathrm{ps} &= \CS{C_F C_A}\Bigl[ -17\zeta_4 + 62\zeta_3 + \frac{770}{9}\zeta_2 - \frac{7403}{18} \Bigr] + \CS{C_F^2}\Bigl[ -38\zeta_4 - 50\zeta_2 + \frac{409}{2} \Bigr] + \CS{C_F\, n_f}\Bigl[ -\frac{80}{9}\zeta_2 + \frac{469}{9} \Bigr]\,,
\label{eq::FpsFin3} \\
F^{\mathrm{fin}\,(4)}_\mathrm{ps} &= \CS{C_F C_A^2}\Bigl[ -90\zeta_5\zeta_2 + 3\zeta_4\zeta_3 + \frac{8161}{24}\zeta_6 + \frac{464}{3}\zeta_3^2 - \frac{69755}{18}\zeta_5 - \frac{2069}{3}\zeta_3\zeta_2 - \frac{2129}{36}\zeta_4 + 5758\zeta_3 + \frac{56575}{27}\zeta_2 \notag\\
&- \frac{3056677}{324} \Bigr] + \CS{C_F^2 C_A}\Bigl[ -\frac{1901}{12}\zeta_6 - 300\zeta_3^2 + \frac{2750}{3}\zeta_5 + \frac{3502}{9}\zeta_3\zeta_2 - \frac{5638}{3}\zeta_4 - \frac{4618}{3}\zeta_3 - \frac{93947}{81}\zeta_2 \notag\\
&+ \frac{362999}{54} \Bigr] + \CS{C_F^3}\Bigl[ \frac{4177}{12}\zeta_6 + 96\zeta_3^2 - \frac{320}{3}\zeta_5 - 24\zeta_3\zeta_2 + \frac{5837}{6}\zeta_4 + 60\zeta_3 - \frac{554}{3}\zeta_2 - \frac{48553}{36} \Bigr] \notag\\
&+ \CS{\frac{d_F^{abcd} d_F^{abcd}}{N_F}}\Bigl[ 608\zeta_6 + 64\zeta_3^2 - \frac{3680}{3}\zeta_5 + 832\zeta_3\zeta_2 + 192\zeta_4 - \frac{2464}{3}\zeta_3 - 160\zeta_2 + 64 \Bigr] + \CS{C_F C_A\, n_f}\Bigl[ \frac{1640}{3}\zeta_5 \notag\\
&+ \frac{136}{3}\zeta_3\zeta_2 - \frac{152}{3}\zeta_4 - \frac{6596}{9}\zeta_3 - \frac{11360}{27}\zeta_2 + \frac{200417}{81} \Bigr] + \CS{C_F^2\, n_f}\Bigl[ \frac{584}{9}\zeta_3\zeta_2 + \frac{430}{3}\zeta_4 - \frac{1060}{3}\zeta_3 - \frac{6400}{81}\zeta_2 \notag\\
&- \frac{6665}{54} \Bigr] + \CS{C_F\, n_f^2}\Bigl[ \frac{152}{9}\zeta_4 + 16\zeta_3 + \frac{352}{27}\zeta_2 - \frac{11305}{81} \Bigr]\,.
\label{eq::FpsFin4}
\end{align}
Computer-readable results for the finite pure-singlet form factor
for general $\mu^2$ can be found in the ancillary files
to this paper.

We can compare our three-loop result to Ref.~\cite{Gehrmann:2021ahy}.
Note, however, that in~\cite{Gehrmann:2021ahy} a different scheme for the infrared
subtraction has been chosen. In fact, we can reproduce the
finite three-loop result of Ref.~\cite{Gehrmann:2021ahy} by
setting $\mu^2=-q^2$ and replacing our infrared factor $Z_q$ as follows
\begin{equation}
  Z_q \to Z_q + a_s \CS{C_F}\, \pi^2
                   \left(\frac{1}{6} + \frac{\ep}{4} \right)
                   + {\cal O}(a_s^2)
                   \,,
\end{equation}
see also Eq.~(14) of Ref.~\cite{Gehrmann:2021ahy}.

Let us comment on the structure of our results, where we compare pure-singlet and non-singlet coefficients
at the same power of $n_f$, separately for the bare form factors and for the finite remainders.
Through the loop orders considered here, the bare pure-singlet coefficient
at $\ell$ loops starts at $1/\ep^{2\ell-3}$, compared to
$1/\ep^{2\ell}$ for the bare non-singlet coefficient.
This is consistent with infrared poles of order $2(\ell-2)$ multiplying the two-loop pure-singlet form factor, which is infrared finite~\cite{Gehrmann:2021ahy},
together with a single ultraviolet pole from the renormalization.
For the coefficients computed here, apart from these leading poles, the maximal transcendental weight in each order of $\ep$ is lower by two units for the bare pure-singlet coefficients than for the bare non-singlet ones.
The only exception is the $\ep^0$ coefficient at four loops, where the color structure $C_F C_A^2$ contains the weight-seven terms
$-90\,\zeta_5\zeta_2+3\,\zeta_4\zeta_3$, one unit below the non-singlet case.
This is an observation about the explicit coefficients, rather than an
assumption of an all-orders bound on their transcendental weight.

A similar pattern is observed for the finite remainders.
At three loops, the maximal transcendental weight of the pure-singlet remainder is four for the $n_f^0$ terms and two for the $n_f^1$ terms,
compared to six and five, respectively, for the non-singlet remainder, in line with the observations of Ref.~\cite{Gehrmann:2021ahy}.
At four loops, the maximal weight of the pure-singlet remainder is seven, five, and four for the $n_f^0$, $n_f^1$, and $n_f^2$ terms, respectively,
while it is eight, seven, and six for the non-singlet remainder.
The weight-seven contribution to Eq.~(\ref{eq::FpsFin4}) arises only from the color structure $C_F C_A^2$ and is given by
the same combination $-90\,\zeta_5\zeta_2+3\,\zeta_4\zeta_3$ as in the bare form factor; all other $n_f^0$ color structures have weight six or lower.
Furthermore, $\zeta_7$ and the multiple zeta value $\zeta_{5,3}$ do not appear in our pure-singlet results, neither in the bare coefficients nor in the finite remainders.
In the non-singlet case, both constants are present in the bare coefficients starting from two loops and in the finite remainder at four loops.


\section{\label{sec::conclusion}Conclusions}

In this paper, we calculate the four-loop corrections to the
axial-vector quark form factor. 
To calculate the pure-singlet contribution,
we employ Larin's prescription for the treatment of $\gamma_5$ in dimensional regularization and the renormalization of the axial-vector currents.
For the four-loop renormalization, we employ the counterterms of Ref.~\cite{Chen:2021gxv},
which include finite counterterms that restore the axial Ward identities
broken by the $\gamma_5$ scheme.
We also compute the non-singlet axial-vector form factor to four-loop order
using the same prescription for $\gamma_5$ as for the pure-singlet case.
After applying the relevant counterterms, we reproduce the
known result for the vector form factor, which provides a welcome consistency
check.



\section*{Acknowledgments}

We are grateful to Taushif Ahmed, Joey Huston, Vajravelu Ravindran, Raoul Röntsch, Dominik St\"ockinger, and Matthias Wei\ss{}wange for useful discussions.
We used Claude Opus~5.5 (Anthropic) to improve the language and presentation of the draft,
to typeset and cross-check the formulas, and to format and document the ancillary files
containing our results.
The Feynman diagrams were drawn with \code{JaxoDraw}~\cite{Binosi:2003yf}, which is based on
\code{Axodraw}~\cite{Vermaseren:1994je}.
We thank the High Performance Computing Center (HPCC) at Michigan State
University for providing computational resources.
This research was supported by the Deutsche Forschungsgemeinschaft
(DFG, German Research Foundation) under Grant No.\ 396021762 — TRR 257
``Particle Physics Phenomenology after the Higgs Discovery'' and 
by the Italian Ministry of Universities and Research through Grant No.\ PRIN 2022BCXSW9.


\appendix


\section{\label{app::Casimir}Casimir invariants}

In this appendix, we describe the color factors used in this paper.
$C_R$ denotes the quadratic Casimir operator,
$d_R^{abcd}$ the fully symmetric tensor originating from the
trace over generators,
and $N_R$ the dimension of the representation $R$, with $R=F,A$ for the
fundamental and adjoint representation, respectively.
Throughout, we use the normalization $T_F=1/2$ for the generators of the fundamental representation, $\mathrm{Tr}(T^aT^b)=T_F\,\delta^{ab}$.
For an $SU(N_c)$ gauge group, the invariants are obtained as
\begin{alignat}{2}
N_F &= N_c\,,&
N_A &= N_c^2-1\,,\notag\\
C_F &= \frac{N_c^2-1}{2 N_c}\,,&
C_A &= N_c\,,\notag\\
\frac{d_F^{abcd}d_F^{abcd}}{N_F} &= \frac{(N_c^4-6N_c^2+18)(N_c^2-1)}{96N_c^3}\,,\quad
&
\frac{d_F^{abcd}d_A^{abcd}}{N_F} &= \frac{(N_c^2-1)(N_c^2+6)}{48}\,.
\label{eq::casimir}
\end{alignat}



\section{\label{app::Z}Axial-vector current renormalization constants}

The ultraviolet renormalization constant $Z_\mathrm{ns}$ for the non-singlet axial current, see Eq.~(\ref{eq::FnsFsREN}), is fixed by
restoring the conservation equation $\partial_\mu [ J^\mu_\mathrm{ns}]_\mathrm{ren}
=0$ in the renormalized theory.  Its anomalous dimension
vanishes identically, as expected for a conserved current.
The explicit results of Ref.~\cite{Chen:2021gxv} for the minimal pole subtraction constant and the finite symmetry-restoring constant read
\begin{align}
Z^{\overline{\mathrm{MS}}}_\mathrm{ns} &= 1 + \coupl{a_s^2}\Biggl\{ \CS{C_F C_A}\biggl[ \pole{\frac{1}{\ep}}\Bigl( \frac{22}{3} \Bigr) \biggr] + \CS{C_F\, n_f}\biggl[ \pole{\frac{1}{\ep}}\Bigl( -\frac{4}{3} \Bigr) \biggr] \Biggr\} + \coupl{a_s^3}\Biggl\{ \CS{C_F C_A^2}\biggl[ \pole{\frac{1}{\ep^2}}\Bigl( -\frac{484}{27} \Bigr) + \pole{\frac{1}{\ep}}\Bigl( \frac{3578}{81} \Bigr) \biggr] \notag\\
&+ \CS{C_F^2 C_A}\biggl[ \pole{\frac{1}{\ep}}\Bigl( -\frac{308}{9} \Bigr) \biggr] + \CS{C_F C_A\, n_f}\biggl[ \pole{\frac{1}{\ep^2}}\Bigl( \frac{176}{27} \Bigr) + \pole{\frac{1}{\ep}}\Bigl( -\frac{832}{81} \Bigr) \biggr] + \CS{C_F^2\, n_f}\biggl[ \pole{\frac{1}{\ep}}\Bigl( \frac{32}{9} \Bigr) \biggr] + \CS{C_F\, n_f^2}\biggl[ \pole{\frac{1}{\ep^2}}\Bigl( -\frac{16}{27} \Bigr) \notag\\
&+ \pole{\frac{1}{\ep}}\Bigl( \frac{8}{81} \Bigr) \biggr] \Biggr\} + \coupl{a_s^4}\Biggl\{ \CS{C_F C_A^3}\biggl[ \pole{\frac{1}{\ep^3}}\Bigl( \frac{1331}{27} \Bigr) + \pole{\frac{1}{\ep^2}}\Bigl( -\frac{26411}{162} \Bigr) + \pole{\frac{1}{\ep}}\Bigl( -154\zeta_3 + \frac{36607}{108} \Bigr) \biggr] + \CS{C_F^2 C_A^2}\biggl[ \pole{\frac{1}{\ep^2}}\Bigl( 121 \Bigr) \notag\\
&+ \pole{\frac{1}{\ep}}\Bigl( 440\zeta_3 - \frac{29309}{54} \Bigr) \biggr] + \CS{C_F^3 C_A}\biggl[ \pole{\frac{1}{\ep}}\Bigl( -264\zeta_3 + \frac{935}{6} \Bigr) \biggr] + \CS{C_F C_A^2\, n_f}\biggl[ \pole{\frac{1}{\ep^3}}\Bigl( -\frac{242}{9} \Bigr) + \pole{\frac{1}{\ep^2}}\Bigl( \frac{631}{9} \Bigr) + \pole{\frac{1}{\ep}}\Bigl( -\frac{4}{3}\zeta_3 \notag\\
&- \frac{8029}{81} \Bigr) \biggr] + \CS{C_F^2 C_A\, n_f}\biggl[ \pole{\frac{1}{\ep^2}}\Bigl( -\frac{88}{3} \Bigr) + \pole{\frac{1}{\ep}}\Bigl( -\frac{152}{3}\zeta_3 + \frac{2381}{27} \Bigr) \biggr] + \CS{C_F^3\, n_f}\biggl[ \pole{\frac{1}{\ep}}\Bigl( 48\zeta_3 - \frac{40}{3} \Bigr) \biggr] \notag\\
&+ \CS{C_F C_A\, n_f^2}\biggl[ \pole{\frac{1}{\ep^3}}\Bigl( \frac{44}{9} \Bigr) + \pole{\frac{1}{\ep^2}}\Bigl( -\frac{206}{27} \Bigr) + \pole{\frac{1}{\ep}}\Bigl( \frac{16}{3}\zeta_3 + \frac{367}{162} \Bigr) \biggr] + \CS{C_F^2\, n_f^2}\biggl[ \pole{\frac{1}{\ep^2}}\Bigl( \frac{4}{3} \Bigr) + \pole{\frac{1}{\ep}}\Bigl( -\frac{16}{3}\zeta_3 + \frac{20}{27} \Bigr) \biggr] \notag\\
&+ \CS{C_F\, n_f^3}\biggl[ \pole{\frac{1}{\ep^3}}\Bigl( -\frac{8}{27} \Bigr) + \pole{\frac{1}{\ep^2}}\Bigl( \frac{4}{81} \Bigr) + \pole{\frac{1}{\ep}}\Bigl( \frac{26}{81} \Bigr) \biggr] \Biggr\}\,,
\label{eq::Zns_MS} \\
Z^\mathrm{f}_\mathrm{ns} &= 1 + \coupl{a_s}\biggl\{ \CS{C_F}\Bigl[ -4 \Bigr] \biggr\} + \coupl{a_s^2}\biggl\{ \CS{C_F C_A}\Bigl[ -\frac{107}{9} \Bigr] + \CS{C_F^2}\Bigl[ 22 \Bigr] + \CS{C_F\, n_f}\Bigl[ \frac{2}{9} \Bigr] \biggr\} + \coupl{a_s^3}\biggl\{ \CS{C_F C_A^2}\Bigl[ 56\zeta_3 - \frac{2147}{27} \Bigr] \notag\\
&+ \CS{C_F^2 C_A}\Bigl[ -160\zeta_3 + \frac{5834}{27} \Bigr] + \CS{C_F^3}\Bigl[ 96\zeta_3 - \frac{370}{3} \Bigr] + \CS{C_F C_A\, n_f}\Bigl[ \frac{32}{3}\zeta_3 + \frac{356}{81} \Bigr] + \CS{C_F^2\, n_f}\Bigl[ -\frac{32}{3}\zeta_3 - \frac{62}{27} \Bigr] \notag\\
&+ \CS{C_F\, n_f^2}\Bigl[ \frac{52}{81} \Bigr] \biggr\} + \coupl{a_s^4}\biggl\{ \CS{C_F C_A^3}\Bigl[ -\frac{4120}{3}\zeta_5 - 231\zeta_4 + \frac{10498}{27}\zeta_3 - \frac{324575}{648} \Bigr] + \CS{C_F^2 C_A^2}\Bigl[ \frac{17020}{3}\zeta_5 + 660\zeta_4 \notag\\
&- 1570\zeta_3 + \frac{10619}{6} \Bigr] + \CS{C_F^3 C_A}\Bigl[ -6760\zeta_5 - 396\zeta_4 + \frac{3332}{3}\zeta_3 - \frac{232949}{108} \Bigr] + \CS{C_F^4}\Bigl[ 1840\zeta_5 + 564\zeta_3 + \frac{1553}{2} \Bigr] \notag\\
&+ \CS{\frac{d_F^{abcd} d_A^{abcd}}{N_F}}\Bigl[ 960\zeta_5 + 760\zeta_3 - \frac{16}{3} \Bigr] + \CS{C_F C_A^2\, n_f}\Bigl[ -\frac{200}{3}\zeta_5 - 2\zeta_4 + \frac{1118}{9}\zeta_3 + \frac{18841}{324} \Bigr] + \CS{C_F^2 C_A\, n_f}\Bigl[ -\frac{40}{3}\zeta_5 \notag\\
&- 76\zeta_4 - \frac{1312}{9}\zeta_3 - \frac{1705}{81} \Bigr] + \CS{C_F^3\, n_f}\Bigl[ 80\zeta_5 + 72\zeta_4 + \frac{116}{3}\zeta_3 - \frac{850}{27} \Bigr] + \CS{\frac{d_F^{abcd} d_F^{abcd}}{N_F}\, n_f}\Bigl[ 64\zeta_3 - \frac{304}{3} \Bigr] \notag\\
&+ \CS{C_F C_A\, n_f^2}\Bigl[ 8\zeta_4 - \frac{88}{9}\zeta_3 + \frac{73}{54} \Bigr] + \CS{C_F^2\, n_f^2}\Bigl[ -8\zeta_4 + \frac{88}{9}\zeta_3 - \frac{719}{81} \Bigr] + \CS{C_F\, n_f^3}\Bigl[ -\frac{16}{27}\zeta_3 + \frac{5}{9} \Bigr] \biggr\}\,,
\label{eq::Zns_finite}
\end{align}

from which $Z_\mathrm{ns}$ is constructed according to Eq.~\eqref{eq::ZnsZps}.

Unlike the non-singlet current, the singlet axial current acquires a
non-vanishing anomalous dimension. Its renormalization constant
$Z_\mathrm{s}$, see Eq.~\eqref{eq::FnsFsREN}, is fixed by requiring
$\partial_\mu [J^\mu_\mathrm{s}]_\mathrm{ren} = a_s n_f T_F [ F \tilde{F} ]_\mathrm{ren}$ with $T_F=1/2$ to hold after renormalization.
The resulting minimal pole subtraction and finite symmetry-restoring constants obtained in Ref.~\cite{Chen:2021gxv} read
\begin{align}
Z^{\overline{\mathrm{MS}}}_\mathrm{s} &= 1 + \coupl{a_s^2}\Biggl\{ \CS{C_F C_A}\biggl[ \pole{\frac{1}{\ep}}\Bigl( \frac{22}{3} \Bigr) \biggr] + \CS{C_F\, n_f}\biggl[ \pole{\frac{1}{\ep}}\Bigl( \frac{5}{3} \Bigr) \biggr] \Biggr\} + \coupl{a_s^3}\Biggl\{ \CS{C_F C_A^2}\biggl[ \pole{\frac{1}{\ep^2}}\Bigl( -\frac{484}{27} \Bigr) + \pole{\frac{1}{\ep}}\Bigl( \frac{3578}{81} \Bigr) \biggr] \notag\\
&+ \CS{C_F^2 C_A}\biggl[ \pole{\frac{1}{\ep}}\Bigl( -\frac{308}{9} \Bigr) \biggr] + \CS{C_F C_A\, n_f}\biggl[ \pole{\frac{1}{\ep^2}}\Bigl( -\frac{22}{27} \Bigr) + \pole{\frac{1}{\ep}}\Bigl( \frac{149}{81} \Bigr) \biggr] + \CS{C_F^2\, n_f}\biggl[ \pole{\frac{1}{\ep}}\Bigl( -\frac{22}{9} \Bigr) \biggr] + \CS{C_F\, n_f^2}\biggl[ \pole{\frac{1}{\ep^2}}\Bigl( \frac{20}{27} \Bigr) \notag\\
&+ \pole{\frac{1}{\ep}}\Bigl( \frac{26}{81} \Bigr) \biggr] \Biggr\} + \coupl{a_s^4}\Biggl\{ \CS{C_F C_A^3}\biggl[ \pole{\frac{1}{\ep^3}}\Bigl( \frac{1331}{27} \Bigr) + \pole{\frac{1}{\ep^2}}\Bigl( -\frac{26411}{162} \Bigr) + \pole{\frac{1}{\ep}}\Bigl( -154\zeta_3 + \frac{36607}{108} \Bigr) \biggr] + \CS{C_F^2 C_A^2}\biggl[ \pole{\frac{1}{\ep^2}}\Bigl( 121 \Bigr) \notag\\
&+ \pole{\frac{1}{\ep}}\Bigl( 440\zeta_3 - \frac{29309}{54} \Bigr) \biggr] + \CS{C_F^3 C_A}\biggl[ \pole{\frac{1}{\ep}}\Bigl( -264\zeta_3 + \frac{935}{6} \Bigr) \biggr] + \CS{C_F C_A^2\, n_f}\biggl[ \pole{\frac{1}{\ep^3}}\Bigl( -\frac{121}{18} \Bigr) + \pole{\frac{1}{\ep^2}}\Bigl( \frac{713}{36} \Bigr) \notag\\
&+ \pole{\frac{1}{\ep}}\Bigl( -\frac{437}{6}\zeta_3 - \frac{15593}{648} \Bigr) \biggr] + \CS{C_F^2 C_A\, n_f}\biggl[ \pole{\frac{1}{\ep^2}}\Bigl( \frac{55}{6} \Bigr) + \pole{\frac{1}{\ep}}\Bigl( \frac{46}{3}\zeta_3 - \frac{1897}{108} \Bigr) \biggr] + \CS{C_F^3\, n_f}\biggl[ \pole{\frac{1}{\ep}}\Bigl( 48\zeta_3 + \frac{29}{12} \Bigr) \biggr] \notag\\
&+ \CS{C_F C_A\, n_f^2}\biggl[ \pole{\frac{1}{\ep^3}}\Bigl( -\frac{22}{9} \Bigr) + \pole{\frac{1}{\ep^2}}\Bigl( \frac{76}{27} \Bigr) + \pole{\frac{1}{\ep}}\Bigl( -\frac{53}{3}\zeta_3 - \frac{31}{81} \Bigr) \biggr] + \CS{C_F^2\, n_f^2}\biggl[ \pole{\frac{1}{\ep^2}}\Bigl( \frac{11}{6} \Bigr) + \pole{\frac{1}{\ep}}\Bigl( \frac{56}{3}\zeta_3 - \frac{851}{54} \Bigr) \biggr] \notag\\
&+ \CS{C_F\, n_f^3}\biggl[ \pole{\frac{1}{\ep^3}}\Bigl( \frac{10}{27} \Bigr) + \pole{\frac{1}{\ep^2}}\Bigl( \frac{13}{81} \Bigr) + \pole{\frac{1}{\ep}}\Bigl( -\frac{35}{162} \Bigr) \biggr] \Biggr\}\,,
\label{eq::Zs_MS} \\
Z^\mathrm{f}_\mathrm{s} &= 1 + \coupl{a_s}\biggl\{ \CS{C_F}\Bigl[ -4 \Bigr] \biggr\} + \coupl{a_s^2}\biggl\{ \CS{C_F C_A}\Bigl[ -\frac{107}{9} \Bigr] + \CS{C_F^2}\Bigl[ 22 \Bigr] + \CS{C_F\, n_f}\Bigl[ \frac{31}{18} \Bigr] \biggr\} + \coupl{a_s^3}\biggl\{ \CS{C_F C_A^2}\Bigl[ 56\zeta_3 - \frac{2147}{27} \Bigr] \notag\\
&+ \CS{C_F^2 C_A}\Bigl[ -160\zeta_3 + \frac{5834}{27} \Bigr] + \CS{C_F^3}\Bigl[ 96\zeta_3 - \frac{370}{3} \Bigr] + \CS{C_F C_A\, n_f}\Bigl[ \frac{110}{3}\zeta_3 - \frac{133}{81} \Bigr] + \CS{C_F^2\, n_f}\Bigl[ -\frac{104}{3}\zeta_3 + \frac{497}{54} \Bigr] \notag\\
&+ \CS{C_F\, n_f^2}\Bigl[ \frac{316}{81} \Bigr] \biggr\} + \coupl{a_s^4}\biggl\{ \CS{C_F C_A^3}\Bigl[ -\frac{4120}{3}\zeta_5 - 231\zeta_4 + \frac{10498}{27}\zeta_3 - \frac{324575}{648} \Bigr] + \CS{C_F^2 C_A^2}\Bigl[ \frac{17020}{3}\zeta_5 + 660\zeta_4 \notag\\
&- 1570\zeta_3 + \frac{10619}{6} \Bigr] + \CS{C_F^3 C_A}\Bigl[ -6760\zeta_5 - 396\zeta_4 + \frac{3332}{3}\zeta_3 - \frac{232949}{108} \Bigr] + \CS{C_F^4}\Bigl[ 1840\zeta_5 + 564\zeta_3 + \frac{1553}{2} \Bigr] \notag\\
&+ \CS{\frac{d_F^{abcd} d_A^{abcd}}{N_F}}\Bigl[ 960\zeta_5 + 760\zeta_3 - \frac{16}{3} \Bigr] + \CS{C_F C_A^2\, n_f}\Bigl[ -\frac{845}{4}\zeta_5 - \frac{437}{4}\zeta_4 + \frac{3941}{9}\zeta_3 + \frac{98815}{1296} \Bigr] \notag\\
&+ \CS{C_F^2 C_A\, n_f}\Bigl[ -\frac{370}{3}\zeta_5 + 23\zeta_4 - \frac{8807}{18}\zeta_3 + \frac{10687}{162} \Bigr] + \CS{C_F^3\, n_f}\Bigl[ 260\zeta_5 + 72\zeta_4 + \frac{443}{3}\zeta_3 - \frac{43025}{216} \Bigr] \notag\\
&+ \CS{\frac{d_F^{abcd} d_F^{abcd}}{N_F}\, n_f}\Bigl[ -260\zeta_5 + 132\zeta_3 - \frac{160}{3} \Bigr] + \CS{C_F C_A\, n_f^2}\Bigl[ \frac{91}{2}\zeta_4 - \frac{1037}{18}\zeta_3 - \frac{235}{36} \Bigr] + \CS{C_F^2\, n_f^2}\Bigl[ -44\zeta_4 + \frac{484}{9}\zeta_3 \notag\\
&- \frac{5971}{648} \Bigr] + \CS{C_F\, n_f^3}\Bigl[ -\frac{124}{27}\zeta_3 + \frac{17}{4} \Bigr] \biggr\}\,,
\label{eq::Zs_finite}
\end{align}

from which $Z_\mathrm{s}$ is constructed according to Eq.~\eqref{eq::ZnsZps}.



\section{\label{app::FF}Bare non-singlet axial-vector form factor}

Our results for the coefficients of the bare non-singlet axial-vector form factor, defined in Eq.~\eqref{eq::FbarePert}, read
\begin{align}
F^{(1)}_\mathrm{ns} &= \CS{C_F}\biggl[ \pole{\frac{1}{\ep^2}}\Bigl( -2 \Bigr) + \pole{\frac{1}{\ep}}\Bigl( -3 \Bigr) + \Bigl( \zeta_2 - 4 \Bigr) + \pole{\ep}\Bigl( \frac{14}{3}\zeta_3 + \frac{3}{2}\zeta_2 - \frac{16}{3} \Bigr) + \pole{\ep^2}\Bigl( \frac{47}{8}\zeta_4 + 7\zeta_3 + 2\zeta_2 - \frac{80}{9} \Bigr) + \pole{\ep^3}\Bigl( \frac{62}{5}\zeta_5 \notag\\
&- \frac{7}{3}\zeta_3\zeta_2 + \frac{141}{16}\zeta_4 + \frac{28}{3}\zeta_3 + \frac{8}{3}\zeta_2 - \frac{448}{27} \Bigr) + \pole{\ep^4}\Bigl( \frac{949}{64}\zeta_6 - \frac{49}{9}\zeta_3^2 + \frac{93}{5}\zeta_5 - \frac{7}{2}\zeta_3\zeta_2 + \frac{47}{4}\zeta_4 + \frac{112}{9}\zeta_3 + \frac{40}{9}\zeta_2 \notag\\
&- \frac{2624}{81} \Bigr) + \pole{\ep^5}\Bigl( \frac{254}{7}\zeta_7 - \frac{31}{5}\zeta_5\zeta_2 - \frac{329}{24}\zeta_4\zeta_3 + \frac{2847}{128}\zeta_6 - \frac{49}{6}\zeta_3^2 + \frac{124}{5}\zeta_5 - \frac{14}{3}\zeta_3\zeta_2 + \frac{47}{3}\zeta_4 + \frac{560}{27}\zeta_3 + \frac{224}{27}\zeta_2 \notag\\
&- \frac{15616}{243} \Bigr) + \pole{\ep^6}\Bigl( \frac{18593}{512}\zeta_8 - \frac{434}{15}\zeta_5\zeta_3 + \frac{49}{18}\zeta_3^2\zeta_2 + \frac{381}{7}\zeta_7 - \frac{93}{10}\zeta_5\zeta_2 - \frac{329}{16}\zeta_4\zeta_3 + \frac{949}{32}\zeta_6 - \frac{98}{9}\zeta_3^2 + \frac{496}{15}\zeta_5 \notag\\
&- \frac{56}{9}\zeta_3\zeta_2 + \frac{235}{9}\zeta_4 + \frac{3136}{81}\zeta_3 + \frac{1312}{81}\zeta_2 - \frac{93440}{729} \Bigr) \biggr]\,,
\label{eq::FnsBare1} \\
F^{(2)}_\mathrm{ns} &= \CS{C_F C_A}\biggl[ \pole{\frac{1}{\ep^3}}\Bigl( -\frac{11}{6} \Bigr) + \pole{\frac{1}{\ep^2}}\Bigl( \zeta_2 - \frac{83}{9} \Bigr) + \pole{\frac{1}{\ep}}\Bigl( 13\zeta_3 - \frac{11}{6}\zeta_2 - \frac{3337}{108} \Bigr) + \Bigl( 22\zeta_4 + \frac{467}{9}\zeta_3 - \frac{119}{9}\zeta_2 - \frac{56125}{648} \Bigr) \notag\\
&+ \pole{\ep}\Bigl( 51\zeta_5 - \frac{89}{3}\zeta_3\zeta_2 + \frac{1891}{24}\zeta_4 + \frac{5290}{27}\zeta_3 - \frac{5425}{108}\zeta_2 - \frac{884605}{3888} \Bigr) + \pole{\ep^2}\Bigl( -\frac{809}{16}\zeta_6 - \frac{569}{3}\zeta_3^2 + \frac{3491}{15}\zeta_5 \notag\\
&- \frac{397}{9}\zeta_3\zeta_2 + \frac{10315}{36}\zeta_4 + \frac{113797}{162}\zeta_3 - \frac{111997}{648}\zeta_2 - \frac{13742053}{23328} \Bigr) + \pole{\ep^3}\Bigl( -372\zeta_7 - \frac{497}{5}\zeta_5\zeta_2 - \frac{7103}{12}\zeta_4\zeta_3 \notag\\
&+ \frac{3817}{32}\zeta_6 - \frac{16439}{27}\zeta_3^2 + \frac{41146}{45}\zeta_5 - \frac{2198}{27}\zeta_3\zeta_2 + \frac{446993}{432}\zeta_4 + \frac{2413561}{972}\zeta_3 - \frac{2230429}{3888}\zeta_2 - \frac{215173261}{139968} \Bigr) \notag\\
&+ \pole{\ep^4}\Bigl( 264\zeta_{5,3} - \frac{37621}{12}\zeta_8 - \frac{8266}{5}\zeta_5\zeta_3 + \frac{3029}{9}\zeta_3^2\zeta_2 - \frac{11980}{21}\zeta_7 - \frac{829}{15}\zeta_5\zeta_2 - \frac{66379}{36}\zeta_4\zeta_3 + \frac{40237}{48}\zeta_6 \notag\\
&- \frac{170722}{81}\zeta_3^2 + \frac{878437}{270}\zeta_5 - \frac{48923}{162}\zeta_3\zeta_2 + \frac{9710789}{2592}\zeta_4 + \frac{52057321}{5832}\zeta_3 - \frac{43199845}{23328}\zeta_2 - \frac{3431885557}{839808} \Bigr) \biggr] \notag\\
&+ \CS{C_F^2}\biggl[ \pole{\frac{1}{\ep^4}}\Bigl( 2 \Bigr) + \pole{\frac{1}{\ep^3}}\Bigl( 6 \Bigr) + \pole{\frac{1}{\ep^2}}\Bigl( -2\zeta_2 + \frac{25}{2} \Bigr) + \pole{\frac{1}{\ep}}\Bigl( -\frac{64}{3}\zeta_3 + \frac{263}{12} \Bigr) + \Bigl( -\frac{65}{2}\zeta_4 - 58\zeta_3 + \frac{33}{2}\zeta_2 + \frac{1991}{72} \Bigr) \notag\\
&+ \pole{\ep}\Bigl( -\frac{184}{5}\zeta_5 + \frac{112}{3}\zeta_3\zeta_2 - \frac{171}{2}\zeta_4 - \frac{583}{3}\zeta_3 + \frac{325}{4}\zeta_2 - \frac{2449}{432} \Bigr) + \pole{\ep^2}\Bigl( \frac{1561}{8}\zeta_6 + \frac{2608}{9}\zeta_3^2 - \frac{462}{5}\zeta_5 + 54\zeta_3\zeta_2 \notag\\
&- \frac{2361}{8}\zeta_4 - \frac{13799}{18}\zeta_3 + \frac{7261}{24}\zeta_2 - \frac{551065}{2592} \Bigr) + \pole{\ep^3}\Bigl( \frac{8942}{7}\zeta_7 + \frac{184}{5}\zeta_5\zeta_2 + \frac{2744}{3}\zeta_4\zeta_3 + 480\zeta_6 + \frac{2434}{3}\zeta_3^2 \notag\\
&- 503\zeta_5 + 103\zeta_3\zeta_2 - \frac{19381}{16}\zeta_4 - \frac{334883}{108}\zeta_3 + \frac{146533}{144}\zeta_2 - \frac{16469089}{15552} \Bigr) + \pole{\ep^4}\Bigl( -528\zeta_{5,3} + \frac{217967}{32}\zeta_8 \notag\\
&+ \frac{33248}{15}\zeta_5\zeta_3 - \frac{4576}{9}\zeta_3^2\zeta_2 + \frac{27204}{7}\zeta_7 - 198\zeta_5\zeta_2 + \frac{5109}{2}\zeta_4\zeta_3 + \frac{30647}{32}\zeta_6 + \frac{25927}{9}\zeta_3^2 - \frac{78323}{30}\zeta_5 + \frac{2867}{6}\zeta_3\zeta_2 \notag\\
&- \frac{484213}{96}\zeta_4 - \frac{8129987}{648}\zeta_3 + \frac{2826349}{864}\zeta_2 - \frac{379515241}{93312} \Bigr) \biggr] + \CS{C_F\, n_f}\biggl[ \pole{\frac{1}{\ep^3}}\Bigl( \frac{1}{3} \Bigr) + \pole{\frac{1}{\ep^2}}\Bigl( \frac{14}{9} \Bigr) + \pole{\frac{1}{\ep}}\Bigl( \frac{1}{3}\zeta_2 + \frac{281}{54} \Bigr) \notag\\
&+ \Bigl( -\frac{26}{9}\zeta_3 + \frac{14}{9}\zeta_2 + \frac{5165}{324} \Bigr) + \pole{\ep}\Bigl( -\frac{41}{12}\zeta_4 - \frac{364}{27}\zeta_3 + \frac{281}{54}\zeta_2 + \frac{93605}{1944} \Bigr) + \pole{\ep^2}\Bigl( -\frac{242}{15}\zeta_5 - \frac{26}{9}\zeta_3\zeta_2 - \frac{287}{18}\zeta_4 \notag\\
&- \frac{3653}{81}\zeta_3 + \frac{5165}{324}\zeta_2 + \frac{1690445}{11664} \Bigr) + \pole{\ep^3}\Bigl( -\frac{635}{16}\zeta_6 + \frac{338}{27}\zeta_3^2 - \frac{3388}{45}\zeta_5 - \frac{364}{27}\zeta_3\zeta_2 - \frac{11521}{216}\zeta_4 - \frac{67145}{486}\zeta_3 \notag\\
&+ \frac{93605}{1944}\zeta_2 + \frac{30481973}{69984} \Bigr) + \pole{\ep^4}\Bigl( -\frac{2186}{21}\zeta_7 - \frac{242}{15}\zeta_5\zeta_2 + \frac{533}{18}\zeta_4\zeta_3 - \frac{4445}{24}\zeta_6 + \frac{4732}{81}\zeta_3^2 - \frac{34001}{135}\zeta_5 \notag\\
&- \frac{3653}{81}\zeta_3\zeta_2 - \frac{211765}{1296}\zeta_4 - \frac{1216865}{2916}\zeta_3 + \frac{1690445}{11664}\zeta_2 + \frac{549195485}{419904} \Bigr) \biggr]\,,
\label{eq::FnsBare2} \\
F^{(3)}_\mathrm{ns} &= \CS{C_F C_A^2}\biggl[ \pole{\frac{1}{\ep^4}}\Bigl( -\frac{242}{81} \Bigr) + \pole{\frac{1}{\ep^3}}\Bigl( \frac{88}{27}\zeta_2 - \frac{6521}{243} \Bigr) + \pole{\frac{1}{\ep^2}}\Bigl( -\frac{44}{9}\zeta_4 + \frac{1672}{27}\zeta_3 - \frac{553}{81}\zeta_2 - \frac{35933}{243} \Bigr) + \pole{\frac{1}{\ep}}\Bigl( -\frac{136}{3}\zeta_5 \notag\\
&- \frac{88}{9}\zeta_3\zeta_2 + \frac{401}{3}\zeta_4 + \frac{12106}{27}\zeta_3 - \frac{68497}{486}\zeta_2 - \frac{1413292}{2187} \Bigr) + \Bigl( -\frac{3845}{27}\zeta_6 - \frac{1136}{9}\zeta_3^2 + \frac{2932}{9}\zeta_5 - \frac{710}{9}\zeta_3\zeta_2 \notag\\
&+ \frac{152059}{216}\zeta_4 + \frac{1143265}{486}\zeta_3 - \frac{694258}{729}\zeta_2 - \frac{32449619}{13122} \Bigr) + \pole{\ep}\Bigl( -\frac{211}{18}\zeta_7 - \frac{1568}{9}\zeta_5\zeta_2 - \frac{2204}{9}\zeta_4\zeta_3 - \frac{8009}{216}\zeta_6 \notag\\
&- \frac{71734}{27}\zeta_3^2 + \frac{18001}{5}\zeta_5 + \frac{12275}{27}\zeta_3\zeta_2 + \frac{3554495}{1296}\zeta_4 + \frac{30474677}{2916}\zeta_3 - \frac{43714559}{8748}\zeta_2 - \frac{227177321}{26244} \Bigr) \notag\\
&+ \pole{\ep^2}\Bigl( -\frac{3592}{45}\zeta_{5,3} + \frac{1585387}{810}\zeta_8 + \frac{568}{3}\zeta_5\zeta_3 + \frac{2896}{9}\zeta_3^2\zeta_2 - \frac{176495}{36}\zeta_7 - \frac{23456}{15}\zeta_5\zeta_2 - \frac{19025}{2}\zeta_4\zeta_3 \notag\\
&+ \frac{9211415}{1728}\zeta_6 - \frac{760747}{54}\zeta_3^2 + \frac{17808227}{810}\zeta_5 + \frac{2122807}{324}\zeta_3\zeta_2 + \frac{1011335}{108}\zeta_4 + \frac{242602421}{5832}\zeta_3 - \frac{1236160727}{52488}\zeta_2 \notag\\
&- \frac{13292473291}{472392} \Bigr) \biggr] + \CS{C_F^2 C_A}\biggl[ \pole{\frac{1}{\ep^5}}\Bigl( \frac{11}{3} \Bigr) + \pole{\frac{1}{\ep^4}}\Bigl( -2\zeta_2 + \frac{431}{18} \Bigr) + \pole{\frac{1}{\ep^3}}\Bigl( -26\zeta_3 - \frac{7}{6}\zeta_2 + \frac{5227}{54} \Bigr) + \pole{\frac{1}{\ep^2}}\Bigl( -\frac{83}{2}\zeta_4 \notag\\
&- 210\zeta_3 + \frac{1631}{36}\zeta_2 + \frac{50045}{162} \Bigr) + \pole{\frac{1}{\ep}}\Bigl( -142\zeta_5 + \frac{215}{3}\zeta_3\zeta_2 - \frac{49195}{144}\zeta_4 - \frac{5815}{6}\zeta_3 + \frac{38011}{108}\zeta_2 + \frac{798995}{972} \Bigr) \notag\\
&+ \Bigl( -\frac{18619}{288}\zeta_6 + \frac{1616}{3}\zeta_3^2 - \frac{46594}{45}\zeta_5 + \frac{46}{9}\zeta_3\zeta_2 - \frac{1055515}{864}\zeta_4 - \frac{67495}{18}\zeta_3 + \frac{620981}{324}\zeta_2 + \frac{9843335}{5832} \Bigr) \notag\\
&+ \pole{\ep}\Bigl( -1349\zeta_7 + \frac{4851}{5}\zeta_5\zeta_2 + \frac{9751}{8}\zeta_4\zeta_3 - \frac{1811231}{3456}\zeta_6 + \frac{85649}{18}\zeta_3^2 - \frac{1757749}{270}\zeta_5 - \frac{223903}{108}\zeta_3\zeta_2 - \frac{8627111}{2592}\zeta_4 \notag\\
&- \frac{662021}{54}\zeta_3 + \frac{17642723}{1944}\zeta_2 + \frac{40264943}{34992} \Bigr) + \pole{\ep^2}\Bigl( -\frac{15472}{15}\zeta_{5,3} - \frac{22796551}{8640}\zeta_8 + \frac{72904}{15}\zeta_5\zeta_3 - 1425\zeta_3^2\zeta_2 \notag\\
&+ \frac{415489}{42}\zeta_7 + \frac{53128}{15}\zeta_5\zeta_2 + \frac{1083953}{72}\zeta_4\zeta_3 - \frac{224292821}{20736}\zeta_6 + \frac{1742933}{108}\zeta_3^2 - \frac{30309893}{810}\zeta_5 - \frac{5904911}{324}\zeta_3\zeta_2 \notag\\
&- \frac{37582225}{7776}\zeta_4 - \frac{8519291}{324}\zeta_3 + \frac{464958839}{11664}\zeta_2 - \frac{3080977801}{209952} \Bigr) \biggr] + \CS{C_F^3}\biggl[ \pole{\frac{1}{\ep^6}}\Bigl( -\frac{4}{3} \Bigr) + \pole{\frac{1}{\ep^5}}\Bigl( -6 \Bigr) + \pole{\frac{1}{\ep^4}}\Bigl( 2\zeta_2 \notag\\
&- 17 \Bigr) + \pole{\frac{1}{\ep^3}}\Bigl( \frac{100}{3}\zeta_3 - 3\zeta_2 - \frac{113}{3} \Bigr) + \pole{\frac{1}{\ep^2}}\Bigl( \frac{213}{4}\zeta_4 + 138\zeta_3 - \frac{101}{2}\zeta_2 - \frac{959}{18} \Bigr) + \pole{\frac{1}{\ep}}\Bigl( \frac{644}{5}\zeta_5 - \frac{214}{3}\zeta_3\zeta_2 + \frac{1461}{8}\zeta_4 \notag\\
&+ \frac{1519}{3}\zeta_3 - \frac{1601}{6}\zeta_2 + \frac{4003}{108} \Bigr) + \Bigl( -\frac{45475}{288}\zeta_6 - \frac{1826}{3}\zeta_3^2 + \frac{4238}{5}\zeta_5 + 61\zeta_3\zeta_2 + \frac{7631}{16}\zeta_4 + \frac{4135}{3}\zeta_3 \notag\\
&- \frac{39839}{36}\zeta_2 + \frac{405523}{648} \Bigr) + \pole{\ep}\Bigl( -\frac{11896}{7}\zeta_7 - \frac{7858}{15}\zeta_5\zeta_2 - \frac{19655}{12}\zeta_4\zeta_3 + \frac{321227}{192}\zeta_6 - 1203\zeta_3^2 + \frac{100153}{15}\zeta_5 \notag\\
&+ \frac{8651}{6}\zeta_3\zeta_2 + \frac{5069}{16}\zeta_4 + \frac{1765}{18}\zeta_3 - \frac{898493}{216}\zeta_2 + \frac{10994251}{3888} \Bigr) + \pole{\ep^2}\Bigl( \frac{4160}{3}\zeta_{5,3} - \frac{74208727}{6912}\zeta_8 - \frac{33148}{3}\zeta_5\zeta_3 \notag\\
&+ 1985\zeta_3^2\zeta_2 + \frac{45168}{7}\zeta_7 - \frac{12361}{5}\zeta_5\zeta_2 - \frac{15491}{8}\zeta_4\zeta_3 + \frac{8399653}{384}\zeta_6 + \frac{34661}{6}\zeta_3^2 + \frac{177443}{5}\zeta_5 + \frac{20373}{2}\zeta_3\zeta_2 \notag\\
&- \frac{2608823}{288}\zeta_4 - \frac{3901637}{108}\zeta_3 - \frac{18992045}{1296}\zeta_2 + \frac{198083635}{23328} \Bigr) \biggr] + \CS{C_F C_A\, n_f}\biggl[ \pole{\frac{1}{\ep^4}}\Bigl( \frac{88}{81} \Bigr) + \pole{\frac{1}{\ep^3}}\Bigl( -\frac{16}{27}\zeta_2 + \frac{2254}{243} \Bigr) \notag\\
&+ \pole{\frac{1}{\ep^2}}\Bigl( -\frac{256}{27}\zeta_3 + \frac{316}{81}\zeta_2 + \frac{12095}{243} \Bigr) + \pole{\frac{1}{\ep}}\Bigl( -22\zeta_4 - \frac{6436}{81}\zeta_3 + \frac{11027}{243}\zeta_2 + \frac{479591}{2187} \Bigr) + \Bigl( -\frac{208}{3}\zeta_5 + \frac{368}{9}\zeta_3\zeta_2 \notag\\
&- \frac{5465}{54}\zeta_4 - \frac{40754}{81}\zeta_3 + \frac{395009}{1458}\zeta_2 + \frac{5751620}{6561} \Bigr) + \pole{\ep}\Bigl( \frac{4331}{54}\zeta_6 + \frac{10816}{27}\zeta_3^2 - \frac{28156}{45}\zeta_5 + \frac{2674}{27}\zeta_3\zeta_2 \notag\\
&- \frac{289487}{648}\zeta_4 - \frac{1993376}{729}\zeta_3 + \frac{5813197}{4374}\zeta_2 + \frac{14546981}{4374} \Bigr) + \pole{\ep^2}\Bigl( 1170\zeta_7 + \frac{3272}{15}\zeta_5\zeta_2 + \frac{4786}{3}\zeta_4\zeta_3 + \frac{74461}{1296}\zeta_6 \notag\\
&+ \frac{218296}{81}\zeta_3^2 - \frac{568898}{135}\zeta_5 - \frac{589}{81}\zeta_3\zeta_2 - \frac{2896079}{1296}\zeta_4 - \frac{60548017}{4374}\zeta_3 + \frac{78791441}{13122}\zeta_2 + \frac{2894566291}{236196} \Bigr) \biggr] \notag\\
&+ \CS{C_F^2\, n_f}\biggl[ \pole{\frac{1}{\ep^5}}\Bigl( -\frac{2}{3} \Bigr) + \pole{\frac{1}{\ep^4}}\Bigl( -\frac{37}{9} \Bigr) + \pole{\frac{1}{\ep^3}}\Bigl( -\frac{1}{3}\zeta_2 - \frac{437}{27} \Bigr) + \pole{\frac{1}{\ep^2}}\Bigl( \frac{146}{9}\zeta_3 - \frac{133}{18}\zeta_2 - \frac{4195}{81} \Bigr) + \pole{\frac{1}{\ep}}\Bigl( \frac{1685}{72}\zeta_4 \notag\\
&+ \frac{2557}{27}\zeta_3 - \frac{2741}{54}\zeta_2 - \frac{67405}{486} \Bigr) + \Bigl( \frac{278}{45}\zeta_5 - \frac{343}{9}\zeta_3\zeta_2 + \frac{40745}{432}\zeta_4 + \frac{43121}{81}\zeta_3 - \frac{41779}{162}\zeta_2 - \frac{815065}{2916} \Bigr) \notag\\
&+ \pole{\ep}\Bigl( -\frac{875381}{1728}\zeta_6 - \frac{5771}{9}\zeta_3^2 + \frac{5863}{135}\zeta_5 - \frac{8515}{54}\zeta_3\zeta_2 + \frac{639769}{1296}\zeta_4 + \frac{733891}{243}\zeta_3 - \frac{1124941}{972}\zeta_2 - \frac{2332369}{17496} \Bigr) \notag\\
&+ \pole{\ep^2}\Bigl( -\frac{294430}{63}\zeta_7 + \frac{953}{15}\zeta_5\zeta_2 - \frac{172799}{72}\zeta_4\zeta_3 - \frac{33383273}{10368}\zeta_6 - \frac{208487}{54}\zeta_3^2 + \frac{821483}{405}\zeta_5 - \frac{115823}{162}\zeta_3\zeta_2 \notag\\
&+ \frac{12578687}{3888}\zeta_4 + \frac{24309061}{1458}\zeta_3 - \frac{28596697}{5832}\zeta_2 + \frac{291911207}{104976} \Bigr) \biggr] + \CS{C_F\, n_f^2}\biggl[ \pole{\frac{1}{\ep^4}}\Bigl( -\frac{8}{81} \Bigr) + \pole{\frac{1}{\ep^3}}\Bigl( -\frac{188}{243} \Bigr) \notag\\
&+ \pole{\frac{1}{\ep^2}}\Bigl( -\frac{4}{9}\zeta_2 - 4 \Bigr) + \pole{\frac{1}{\ep}}\Bigl( \frac{136}{81}\zeta_3 - \frac{94}{27}\zeta_2 - \frac{39100}{2187} \Bigr) + \Bigl( -\frac{83}{54}\zeta_4 + \frac{3196}{243}\zeta_3 - 18\zeta_2 - \frac{494980}{6561} \Bigr) + \pole{\ep}\Bigl( \frac{2248}{135}\zeta_5 \notag\\
&+ \frac{68}{9}\zeta_3\zeta_2 - \frac{3901}{324}\zeta_4 + 68\zeta_3 - \frac{19550}{243}\zeta_2 - \frac{2034520}{6561} \Bigr) + \pole{\ep^2}\Bigl( \frac{44651}{1296}\zeta_6 - \frac{1156}{81}\zeta_3^2 + \frac{52828}{405}\zeta_5 + \frac{1598}{27}\zeta_3\zeta_2 \notag\\
&- \frac{249}{4}\zeta_4 + \frac{664700}{2187}\zeta_3 - \frac{247490}{729}\zeta_2 - \frac{74287280}{59049} \Bigr) \biggr]\,,
\label{eq::FnsBare3} \\
F^{(4)}_\mathrm{ns} &= \CS{C_F C_A^3}\biggl[ \pole{\frac{1}{\ep^5}}\Bigl( -\frac{1331}{216} \Bigr) + \pole{\frac{1}{\ep^4}}\Bigl( \frac{121}{12}\zeta_2 - \frac{5863}{72} \Bigr) + \pole{\frac{1}{\ep^3}}\Bigl( -\frac{121}{4}\zeta_4 + \frac{3025}{12}\zeta_3 - \frac{1927}{108}\zeta_2 - \frac{22859}{36} \Bigr) + \pole{\frac{1}{\ep^2}}\Bigl( \frac{313}{12}\zeta_6 \notag\\
&+ \frac{1}{2}\zeta_3^2 - \frac{13013}{36}\zeta_5 - 77\zeta_3\zeta_2 + \frac{14465}{24}\zeta_4 + \frac{223525}{81}\zeta_3 - \frac{31177}{36}\zeta_2 - \frac{22294207}{5832} \Bigr) + \pole{\frac{1}{\ep}}\Bigl( \frac{45511}{48}\zeta_7 - \frac{206}{3}\zeta_5\zeta_2 \notag\\
&+ \frac{1033}{12}\zeta_4\zeta_3 - \frac{77357}{54}\zeta_6 - \frac{52547}{36}\zeta_3^2 + \frac{77285}{108}\zeta_5 + \frac{1034}{9}\zeta_3\zeta_2 + \frac{504629}{108}\zeta_4 + \frac{1065731}{54}\zeta_3 - \frac{5662379}{648}\zeta_2 \notag\\
&- \frac{457935545}{23328} \Bigr) + \Bigl( -\frac{14161}{30}\zeta_{5,3} + \frac{10233079}{2160}\zeta_8 + \frac{21577}{6}\zeta_5\zeta_3 - \frac{1963}{3}\zeta_3^2\zeta_2 + \frac{199283}{48}\zeta_7 - \frac{20821}{9}\zeta_5\zeta_2 \notag\\
&- \frac{68311}{18}\zeta_4\zeta_3 - \frac{3960901}{2592}\zeta_6 - \frac{3175501}{108}\zeta_3^2 + \frac{97220947}{3240}\zeta_5 + \frac{4211479}{324}\zeta_3\zeta_2 + \frac{1400333}{72}\zeta_4 + \frac{36046955}{324}\zeta_3 \notag\\
&- \frac{745909007}{11664}\zeta_2 - \frac{3138281419}{34992} \Bigr) \biggr] + \CS{C_F^2 C_A^2}\biggl[ \pole{\frac{1}{\ep^6}}\Bigl( \frac{4961}{648} \Bigr) + \pole{\frac{1}{\ep^5}}\Bigl( -\frac{451}{54}\zeta_2 + \frac{38657}{486} \Bigr) + \pole{\frac{1}{\ep^4}}\Bigl( \frac{397}{36}\zeta_4 - \frac{7975}{54}\zeta_3 \notag\\
&- \frac{179}{36}\zeta_2 + \frac{947453}{1944} \Bigr) + \pole{\frac{1}{\ep^3}}\Bigl( \frac{272}{3}\zeta_5 + \frac{293}{9}\zeta_3\zeta_2 - \frac{31259}{108}\zeta_4 - \frac{754991}{486}\zeta_3 + \frac{378359}{972}\zeta_2 + \frac{80060141}{34992} \Bigr) \notag\\
&+ \pole{\frac{1}{\ep^2}}\Bigl( \frac{16997}{54}\zeta_6 + \frac{6065}{18}\zeta_3^2 - \frac{16903}{18}\zeta_5 + \frac{24518}{81}\zeta_3\zeta_2 - \frac{283229}{108}\zeta_4 - \frac{28386751}{2916}\zeta_3 + \frac{22785013}{5832}\zeta_2 \notag\\
&+ \frac{938849711}{104976} \Bigr) + \pole{\frac{1}{\ep}}\Bigl( -\frac{38323}{18}\zeta_7 + \frac{7921}{9}\zeta_5\zeta_2 + \frac{35767}{54}\zeta_4\zeta_3 - \frac{54505}{72}\zeta_6 + \frac{703139}{81}\zeta_3^2 - \frac{5237308}{405}\zeta_5 \notag\\
&- \frac{100087}{27}\zeta_3\zeta_2 - \frac{20537717}{1944}\zeta_4 - \frac{274715665}{5832}\zeta_3 + \frac{314151659}{11664}\zeta_2 + \frac{12246702367}{419904} \Bigr) + \Bigl( \frac{54254}{45}\zeta_{5,3} \notag\\
&- \frac{21476059}{2160}\zeta_8 - \frac{45281}{9}\zeta_5\zeta_3 + \frac{38482}{27}\zeta_3^2\zeta_2 - \frac{4032413}{144}\zeta_7 + \frac{3166909}{270}\zeta_5\zeta_2 + \frac{2067743}{81}\zeta_4\zeta_3 - \frac{22139143}{864}\zeta_6 \notag\\
&+ \frac{109452853}{1458}\zeta_3^2 - \frac{1090418597}{9720}\zeta_5 - \frac{180783221}{2916}\zeta_3\zeta_2 - \frac{203285095}{11664}\zeta_4 - \frac{18060116009}{104976}\zeta_3 + \frac{33642860999}{209952}\zeta_2 \notag\\
&+ \frac{260152876651}{3779136} \Bigr) \biggr] + \CS{C_F^3 C_A}\biggl[ \pole{\frac{1}{\ep^7}}\Bigl( -\frac{11}{3} \Bigr) + \pole{\frac{1}{\ep^6}}\Bigl( 2\zeta_2 - \frac{265}{9} \Bigr) + \pole{\frac{1}{\ep^5}}\Bigl( 26\zeta_3 + 6\zeta_2 - \frac{15125}{108} \Bigr) + \pole{\frac{1}{\ep^4}}\Bigl( 39\zeta_4 \notag\\
&+ \frac{3044}{9}\zeta_3 - \frac{391}{6}\zeta_2 - \frac{328367}{648} \Bigr) + \pole{\frac{1}{\ep^3}}\Bigl( 182\zeta_5 - 96\zeta_3\zeta_2 + \frac{5141}{9}\zeta_4 + \frac{106505}{54}\zeta_3 - \frac{27133}{36}\zeta_2 - \frac{5594345}{3888} \Bigr) \notag\\
&+ \pole{\frac{1}{\ep^2}}\Bigl( \frac{1747}{9}\zeta_6 - 854\zeta_3^2 + \frac{108332}{45}\zeta_5 + \frac{724}{9}\zeta_3\zeta_2 + \frac{250477}{108}\zeta_4 + \frac{2774057}{324}\zeta_3 - \frac{1067785}{216}\zeta_2 - \frac{63779747}{23328} \Bigr) \notag\\
&+ \pole{\frac{1}{\ep}}\Bigl( 6172\zeta_7 - \frac{11548}{5}\zeta_5\zeta_2 - \frac{5254}{3}\zeta_4\zeta_3 + \frac{672709}{216}\zeta_6 - \frac{302497}{27}\zeta_3^2 + \frac{1108279}{54}\zeta_5 + \frac{216401}{27}\zeta_3\zeta_2 + \frac{2189755}{648}\zeta_4 \notag\\
&+ \frac{46757909}{1944}\zeta_3 - \frac{34460893}{1296}\zeta_2 + \frac{178007911}{139968} \Bigr) + \Bigl( \frac{20948}{15}\zeta_{5,3} + \frac{684067}{45}\zeta_8 - \frac{18364}{5}\zeta_5\zeta_3 + \frac{3296}{9}\zeta_3^2\zeta_2 \notag\\
&+ \frac{847073}{56}\zeta_7 - \frac{445861}{45}\zeta_5\zeta_2 - \frac{843011}{27}\zeta_4\zeta_3 + \frac{73964023}{1296}\zeta_6 - \frac{6574663}{162}\zeta_3^2 + \frac{12870442}{81}\zeta_5 + \frac{12729593}{162}\zeta_3\zeta_2 \notag\\
&- \frac{138739973}{3888}\zeta_4 - \frac{342413551}{11664}\zeta_3 - \frac{1018641145}{7776}\zeta_2 + \frac{40056201469}{839808} \Bigr) \biggr] + \CS{C_F^4}\biggl[ \pole{\frac{1}{\ep^8}}\Bigl( \frac{2}{3} \Bigr) + \pole{\frac{1}{\ep^7}}\Bigl( 4 \Bigr) + \pole{\frac{1}{\ep^6}}\Bigl( -\frac{4}{3}\zeta_2 \notag\\
&+ \frac{43}{3} \Bigr) + \pole{\frac{1}{\ep^5}}\Bigl( -\frac{272}{9}\zeta_3 + 4\zeta_2 + \frac{695}{18} \Bigr) + \pole{\frac{1}{\ep^4}}\Bigl( -\frac{148}{3}\zeta_4 - \frac{508}{3}\zeta_3 + \frac{196}{3}\zeta_2 + \frac{14359}{216} \Bigr) + \pole{\frac{1}{\ep^3}}\Bigl( -\frac{3008}{15}\zeta_5 \notag\\
&+ \frac{640}{9}\zeta_3\zeta_2 - 206\zeta_4 - \frac{6214}{9}\zeta_3 + \frac{3511}{9}\zeta_2 - \frac{4219}{162} \Bigr) + \pole{\frac{1}{\ep^2}}\Bigl( -\frac{848}{9}\zeta_6 + \frac{19360}{27}\zeta_3^2 - \frac{8876}{5}\zeta_5 - \frac{880}{3}\zeta_3\zeta_2 \notag\\
&- \frac{986}{3}\zeta_4 - \frac{39502}{27}\zeta_3 + \frac{193943}{108}\zeta_2 - \frac{6073037}{7776} \Bigr) + \pole{\frac{1}{\ep}}\Bigl( -\frac{14162}{21}\zeta_7 + \frac{5792}{5}\zeta_5\zeta_2 + \frac{15520}{9}\zeta_4\zeta_3 - \frac{58751}{12}\zeta_6 \notag\\
&+ \frac{14060}{9}\zeta_3^2 - \frac{70584}{5}\zeta_5 - \frac{38086}{9}\zeta_3\zeta_2 + \frac{53453}{18}\zeta_4 + \frac{1103615}{162}\zeta_3 + \frac{601723}{81}\zeta_2 - \frac{21410923}{5832} \Bigr) + \Bigl( -\frac{32384}{15}\zeta_{5,3} \notag\\
&+ \frac{935822}{135}\zeta_8 + \frac{739328}{45}\zeta_5\zeta_3 - \frac{66392}{27}\zeta_3^2\zeta_2 - \frac{538913}{14}\zeta_7 + \frac{20464}{5}\zeta_5\zeta_2 + \frac{638}{3}\zeta_4\zeta_3 - \frac{1815829}{36}\zeta_6 - \frac{347746}{27}\zeta_3^2 \notag\\
&- \frac{606401}{9}\zeta_5 - \frac{800422}{27}\zeta_3\zeta_2 + \frac{4272659}{108}\zeta_4 + \frac{51865783}{486}\zeta_3 + \frac{114194183}{3888}\zeta_2 - \frac{2759585861}{279936} \Bigr) \biggr] \notag\\
&+ \CS{\frac{d_F^{abcd} d_A^{abcd}}{N_F}}\biggl[ \pole{\frac{1}{\ep^2}}\Bigl( 31\zeta_6 + 12\zeta_3^2 - \frac{110}{3}\zeta_5 - \frac{4}{3}\zeta_3 + 4\zeta_2 \Bigr) + \pole{\frac{1}{\ep}}\Bigl( -\frac{871}{2}\zeta_7 - 128\zeta_5\zeta_2 + 46\zeta_4\zeta_3 - \frac{869}{18}\zeta_6 + \frac{418}{3}\zeta_3^2 \notag\\
&+ \frac{230}{9}\zeta_5 + 224\zeta_3\zeta_2 - \frac{14}{3}\zeta_4 + \frac{976}{9}\zeta_3 + \frac{272}{3}\zeta_2 - 24 \Bigr) + \Bigl( 260\zeta_{5,3} - \frac{248383}{36}\zeta_8 - 5092\zeta_5\zeta_3 - 16\zeta_3^2\zeta_2 + 3518\zeta_7 \notag\\
&- \frac{4744}{3}\zeta_5\zeta_2 + \frac{3292}{3}\zeta_4\zeta_3 + \frac{65812}{27}\zeta_6 + \frac{39986}{9}\zeta_3^2 - \frac{206486}{27}\zeta_5 + \frac{3020}{3}\zeta_3\zeta_2 + \frac{3050}{9}\zeta_4 + \frac{149012}{27}\zeta_3 + \frac{10570}{9}\zeta_2 \notag\\
&- \frac{1564}{3} \Bigr) \biggr] + \CS{C_F C_A^2\, n_f}\biggl[ \pole{\frac{1}{\ep^5}}\Bigl( \frac{121}{36} \Bigr) + \pole{\frac{1}{\ep^4}}\Bigl( -\frac{11}{3}\zeta_2 + \frac{4613}{108} \Bigr) + \pole{\frac{1}{\ep^3}}\Bigl( \frac{11}{2}\zeta_4 - \frac{242}{3}\zeta_3 + \frac{173}{9}\zeta_2 + \frac{420095}{1296} \Bigr) \notag\\
&+ \pole{\frac{1}{\ep^2}}\Bigl( \frac{1093}{18}\zeta_5 + 10\zeta_3\zeta_2 - \frac{1313}{6}\zeta_4 - \frac{24721}{27}\zeta_3 + \frac{24313}{54}\zeta_2 + \frac{15019147}{7776} \Bigr) + \pole{\frac{1}{\ep}}\Bigl( \frac{52451}{216}\zeta_6 + \frac{2815}{18}\zeta_3^2 - \frac{18749}{27}\zeta_5 \notag\\
&+ \frac{2000}{9}\zeta_3\zeta_2 - \frac{12059}{9}\zeta_4 - \frac{581516}{81}\zeta_3 + \frac{2623349}{648}\zeta_2 + \frac{466940491}{46656} \Bigr) + \Bigl( \frac{6943}{24}\zeta_7 + \frac{2755}{9}\zeta_5\zeta_2 + \frac{956}{9}\zeta_4\zeta_3 \notag\\
&+ \frac{902671}{2592}\zeta_6 + \frac{202210}{27}\zeta_3^2 - \frac{37738657}{3240}\zeta_5 - \frac{112577}{108}\zeta_3\zeta_2 - \frac{969221}{216}\zeta_4 - \frac{91005421}{1944}\zeta_3 + \frac{107837551}{3888}\zeta_2 \notag\\
&+ \frac{13231682867}{279936} \Bigr) \biggr] + \CS{C_F^2 C_A\, n_f}\biggl[ \pole{\frac{1}{\ep^6}}\Bigl( -\frac{451}{162} \Bigr) + \pole{\frac{1}{\ep^5}}\Bigl( \frac{41}{27}\zeta_2 - \frac{6740}{243} \Bigr) + \pole{\frac{1}{\ep^4}}\Bigl( \frac{629}{27}\zeta_3 - \frac{373}{81}\zeta_2 - \frac{40018}{243} \Bigr) \notag\\
&+ \pole{\frac{1}{\ep^3}}\Bigl( \frac{2737}{54}\zeta_4 + \frac{75875}{243}\zeta_3 - \frac{425}{3}\zeta_2 - \frac{13247597}{17496} \Bigr) + \pole{\frac{1}{\ep^2}}\Bigl( \frac{632}{3}\zeta_5 - \frac{7328}{81}\zeta_3\zeta_2 + \frac{75967}{162}\zeta_4 + \frac{3282673}{1458}\zeta_3 \notag\\
&- \frac{893774}{729}\zeta_2 - \frac{305236435}{104976} \Bigr) + \pole{\frac{1}{\ep}}\Bigl( \frac{4477}{36}\zeta_6 - \frac{81152}{81}\zeta_3^2 + \frac{860897}{405}\zeta_5 - \frac{9668}{243}\zeta_3\zeta_2 + \frac{543703}{324}\zeta_4 + \frac{9822596}{729}\zeta_3 \notag\\
&- \frac{34159255}{4374}\zeta_2 - \frac{215646491}{23328} \Bigr) + \Bigl( \frac{5669}{4}\zeta_7 - \frac{249194}{135}\zeta_5\zeta_2 - \frac{208622}{81}\zeta_4\zeta_3 - \frac{96275}{36}\zeta_6 - \frac{11438080}{729}\zeta_3^2 \notag\\
&+ \frac{4709971}{243}\zeta_5 + \frac{146921}{27}\zeta_3\zeta_2 + \frac{18059195}{5832}\zeta_4 + \frac{1884521467}{26244}\zeta_3 - \frac{189803365}{4374}\zeta_2 - \frac{77719522499}{3779136} \Bigr) \biggr] \notag\\
&+ \CS{C_F^3\, n_f}\biggl[ \pole{\frac{1}{\ep^7}}\Bigl( \frac{2}{3} \Bigr) + \pole{\frac{1}{\ep^6}}\Bigl( \frac{46}{9} \Bigr) + \pole{\frac{1}{\ep^5}}\Bigl( \frac{1267}{54} \Bigr) + \pole{\frac{1}{\ep^4}}\Bigl( -\frac{92}{3}\zeta_3 + \frac{38}{3}\zeta_2 + \frac{26497}{324} \Bigr) + \pole{\frac{1}{\ep^3}}\Bigl( -\frac{422}{9}\zeta_4 - \frac{2002}{9}\zeta_3 \notag\\
&+ \frac{361}{3}\zeta_2 + \frac{207281}{972} \Bigr) + \pole{\frac{1}{\ep^2}}\Bigl( -\frac{4234}{45}\zeta_5 + \frac{736}{9}\zeta_3\zeta_2 - \frac{5179}{27}\zeta_4 - \frac{71285}{54}\zeta_3 + \frac{13087}{18}\zeta_2 + \frac{3255487}{11664} \Bigr) \notag\\
&+ \pole{\frac{1}{\ep}}\Bigl( \frac{42317}{54}\zeta_6 + \frac{36410}{27}\zeta_3^2 - \frac{185222}{135}\zeta_5 - \frac{232}{27}\zeta_3\zeta_2 - \frac{155741}{324}\zeta_4 - \frac{521675}{81}\zeta_3 + \frac{97946}{27}\zeta_2 - \frac{39530155}{34992} \Bigr) \notag\\
&+ \Bigl( \frac{1153615}{126}\zeta_7 + \frac{6316}{9}\zeta_5\zeta_2 + \frac{114734}{27}\zeta_4\zeta_3 + \frac{335407}{162}\zeta_6 + \frac{547270}{81}\zeta_3^2 - \frac{16730279}{810}\zeta_5 - \frac{245729}{81}\zeta_3\zeta_2 \notag\\
&+ \frac{221971}{486}\zeta_4 - \frac{20486563}{972}\zeta_3 + \frac{10647497}{648}\zeta_2 - \frac{4874732267}{419904} \Bigr) \biggr] + \CS{\frac{d_F^{abcd} d_F^{abcd}}{N_F}\, n_f}\biggl[ \pole{\frac{1}{\ep^2}}\Bigl( \frac{40}{3}\zeta_5 + \frac{8}{3}\zeta_3 - 8\zeta_2 \Bigr) \notag\\
&+ \pole{\frac{1}{\ep}}\Bigl( -\frac{148}{9}\zeta_6 - \frac{152}{3}\zeta_3^2 + \frac{2720}{9}\zeta_5 - 16\zeta_3\zeta_2 + \frac{100}{3}\zeta_4 + \frac{664}{9}\zeta_3 - \frac{568}{3}\zeta_2 + 48 \Bigr) + \Bigl( -1240\zeta_7 + \frac{992}{3}\zeta_5\zeta_2 \notag\\
&- \frac{1976}{3}\zeta_4\zeta_3 + \frac{52025}{54}\zeta_6 + \frac{680}{9}\zeta_3^2 + \frac{95098}{27}\zeta_5 + \frac{92}{3}\zeta_3\zeta_2 + \frac{3776}{9}\zeta_4 - \frac{15142}{27}\zeta_3 - \frac{21566}{9}\zeta_2 + \frac{3494}{3} \Bigr) \biggr] \notag\\
&+ \CS{C_F C_A\, n_f^2}\biggl[ \pole{\frac{1}{\ep^5}}\Bigl( -\frac{11}{18} \Bigr) + \pole{\frac{1}{\ep^4}}\Bigl( \frac{1}{3}\zeta_2 - \frac{395}{54} \Bigr) + \pole{\frac{1}{\ep^3}}\Bigl( \frac{19}{3}\zeta_3 - 5\zeta_2 - \frac{69283}{1296} \Bigr) + \pole{\frac{1}{\ep^2}}\Bigl( \frac{39}{2}\zeta_4 + \frac{2170}{27}\zeta_3 - \frac{2044}{27}\zeta_2 \notag\\
&- \frac{2450293}{7776} \Bigr) + \pole{\frac{1}{\ep}}\Bigl( \frac{784}{9}\zeta_5 - \frac{412}{9}\zeta_3\zeta_2 + \frac{503}{9}\zeta_4 + \frac{57571}{81}\zeta_3 - \frac{390415}{648}\zeta_2 - \frac{77442521}{46656} \Bigr) + \Bigl( -\frac{709}{18}\zeta_6 \notag\\
&- \frac{1714}{3}\zeta_3^2 + \frac{150886}{135}\zeta_5 - \frac{436}{3}\zeta_3\zeta_2 - \frac{4453}{27}\zeta_4 + \frac{2525651}{486}\zeta_3 - \frac{4976227}{1296}\zeta_2 - \frac{2294009653}{279936} \Bigr) \biggr] \notag\\
&+ \CS{C_F^2\, n_f^2}\biggl[ \pole{\frac{1}{\ep^6}}\Bigl( \frac{41}{162} \Bigr) + \pole{\frac{1}{\ep^5}}\Bigl( \frac{574}{243} \Bigr) + \pole{\frac{1}{\ep^4}}\Bigl( \frac{73}{81}\zeta_2 + \frac{2177}{162} \Bigr) + \pole{\frac{1}{\ep^3}}\Bigl( -\frac{2620}{243}\zeta_3 + \frac{3016}{243}\zeta_2 + \frac{131948}{2187} \Bigr) \notag\\
&+ \pole{\frac{1}{\ep^2}}\Bigl( -\frac{536}{81}\zeta_4 - \frac{70444}{729}\zeta_3 + \frac{7495}{81}\zeta_2 + \frac{1497173}{6561} \Bigr) + \pole{\frac{1}{\ep}}\Bigl( \frac{8948}{405}\zeta_5 + \frac{7808}{243}\zeta_3\zeta_2 + \frac{5890}{243}\zeta_4 - \frac{187171}{243}\zeta_3 \notag\\
&+ \frac{1180769}{2187}\zeta_2 + \frac{37265731}{52488} \Bigr) + \Bigl( \frac{47813}{54}\zeta_6 + \frac{689582}{729}\zeta_3^2 + \frac{187364}{1215}\zeta_5 + \frac{177800}{729}\zeta_3\zeta_2 + \frac{22907}{162}\zeta_4 - \frac{77133403}{13122}\zeta_3 \notag\\
&+ \frac{36742045}{13122}\zeta_2 + \frac{1375272109}{944784} \Bigr) \biggr] + \CS{C_F\, n_f^3}\biggl[ \pole{\frac{1}{\ep^5}}\Bigl( \frac{1}{27} \Bigr) + \pole{\frac{1}{\ep^4}}\Bigl( \frac{11}{27} \Bigr) + \pole{\frac{1}{\ep^3}}\Bigl( \frac{10}{27}\zeta_2 + \frac{230}{81} \Bigr) + \pole{\frac{1}{\ep^2}}\Bigl( -\frac{82}{81}\zeta_3 + \frac{110}{27}\zeta_2 \notag\\
&+ \frac{24199}{1458} \Bigr) + \pole{\frac{1}{\ep}}\Bigl( \frac{151}{27}\zeta_4 - \frac{902}{81}\zeta_3 + \frac{2300}{81}\zeta_2 + \frac{261593}{2916} \Bigr) + \Bigl( -\frac{2194}{135}\zeta_5 - \frac{820}{81}\zeta_3\zeta_2 + \frac{1661}{27}\zeta_4 - \frac{18860}{243}\zeta_3 \notag\\
&+ \frac{120995}{729}\zeta_2 + \frac{8168023}{17496} \Bigr) \biggr]\,.
\label{eq::FnsBare4}
\end{align}

In addition to standard Riemann zeta values, the non-singlet results involve the multiple zeta value
\begin{equation}
\zeta_{5,3} = \sum_{m=1}^\infty \sum_{n=1}^{m-1} \frac{1}{m^5 n^3} \approx 0.0377076729848\,.
\label{eq::zeta53}
\end{equation}


\bibliography{references}

\providecommand{\href}[2]{#2}\begingroup\raggedright\begin{thebibliography}{10}

\bibitem{Kramer:1986sg}
G.~Kramer and B.~Lampe, {\it {Two Jet Cross-Section in $e^+ e^-$
  Annihilation}},  {\em Z. Phys. C} {\bf 34} (1987) 497. [Erratum: Z.Phys.C 42,
  504 (1989)].

\bibitem{Matsuura:1987wt}
T.~Matsuura and W.~L. van Neerven, {\it {Second Order Logarithmic Corrections
  to the {Drell-Yan} Cross-section}},  {\em Z. Phys. C} {\bf 38} (1988) 623.

\bibitem{Matsuura:1988sm}
T.~Matsuura, S.~C. van~der Marck, and W.~L. van Neerven, {\it {The Calculation
  of the Second Order Soft and Virtual Contributions to the Drell-Yan
  Cross-Section}},  {\em Nucl. Phys. B} {\bf 319} (1989) 570--622.

\bibitem{Gehrmann:2005pd}
T.~Gehrmann, T.~Huber, and D.~Maitre, {\it {Two-loop quark and gluon
  form-factors in dimensional regularisation}},  {\em Phys. Lett. B} {\bf 622}
  (2005) 295--302, [\href{http://arxiv.org/abs/hep-ph/0507061}{{\tt
  hep-ph/0507061}}].

\bibitem{Baikov:2009bg}
P.~A. Baikov, K.~G. Chetyrkin, A.~V. Smirnov, V.~A. Smirnov, and
  M.~Steinhauser, {\it {Quark and gluon form factors to three loops}},  {\em
  Phys. Rev. Lett.} {\bf 102} (2009) 212002,
  [\href{http://arxiv.org/abs/0902.3519}{{\tt arXiv:0902.3519}}].

\bibitem{Gehrmann:2010ue}
T.~Gehrmann, E.~W.~N. Glover, T.~Huber, N.~Ikizlerli, and C.~Studerus, {\it
  {Calculation of the quark and gluon form factors to three loops in QCD}},
  {\em JHEP} {\bf 06} (2010) 094, [\href{http://arxiv.org/abs/1004.3653}{{\tt
  arXiv:1004.3653}}].

\bibitem{Lee:2010ik}
R.~N. Lee and V.~A. Smirnov, {\it {Analytic Epsilon Expansions of Master
  Integrals Corresponding to Massless Three-Loop Form Factors and Three-Loop
  g-2 up to Four-Loop Transcendentality Weight}},  {\em JHEP} {\bf 02} (2011)
  102, [\href{http://arxiv.org/abs/1010.1334}{{\tt arXiv:1010.1334}}].

\bibitem{Gehrmann:2010tu}
T.~Gehrmann, E.~W.~N. Glover, T.~Huber, N.~Ikizlerli, and C.~Studerus, {\it
  {The quark and gluon form factors to three loops in QCD through to
  O$(\epsilon^2)$}},  {\em JHEP} {\bf 11} (2010) 102,
  [\href{http://arxiv.org/abs/1010.4478}{{\tt arXiv:1010.4478}}].

\bibitem{vonManteuffel:2015gxa}
A.~von Manteuffel, E.~Panzer, and R.~M. Schabinger, {\it {On the Computation of
  Form Factors in Massless QCD with Finite Master Integrals}},  {\em Phys. Rev.
  D} {\bf 93} (2016), no.~12 125014,
  [\href{http://arxiv.org/abs/1510.06758}{{\tt arXiv:1510.06758}}].

\bibitem{Gehrmann:2021ahy}
T.~Gehrmann and A.~Primo, {\it {The three-loop singlet contribution to the
  massless axial-vector quark form factor}},  {\em Phys. Lett. B} {\bf 816}
  (2021) 136223, [\href{http://arxiv.org/abs/2102.12880}{{\tt
  arXiv:2102.12880}}].

\bibitem{Chen:2021rft}
L.~Chen, M.~Czakon, and M.~Niggetiedt, {\it {The complete singlet contribution
  to the massless quark form factor at three loops in QCD}},  {\em JHEP} {\bf
  12} (2021) 095, [\href{http://arxiv.org/abs/2109.01917}{{\tt
  arXiv:2109.01917}}].

\bibitem{Fael:2023zqr}
M.~Fael, F.~Lange, K.~Sch\"onwald, and M.~Steinhauser, {\it {Massive three-loop
  form factors: Anomaly contribution}},  {\em Phys. Rev. D} {\bf 107} (2023),
  no.~9 094017, [\href{http://arxiv.org/abs/2302.00693}{{\tt
  arXiv:2302.00693}}].

\bibitem{Henn:2016men}
J.~M. Henn, A.~V. Smirnov, V.~A. Smirnov, and M.~Steinhauser, {\it {A planar
  four-loop form factor and cusp anomalous dimension in QCD}},  {\em JHEP} {\bf
  05} (2016) 066, [\href{http://arxiv.org/abs/1604.03126}{{\tt
  arXiv:1604.03126}}].

\bibitem{Henn:2016wlm}
J.~Henn, A.~V. Smirnov, V.~A. Smirnov, M.~Steinhauser, and R.~N. Lee, {\it
  {Four-loop photon quark form factor and cusp anomalous dimension in the
  large-$N_c$ limit of QCD}},  {\em JHEP} {\bf 03} (2017) 139,
  [\href{http://arxiv.org/abs/1612.04389}{{\tt arXiv:1612.04389}}].

\bibitem{vonManteuffel:2016xki}
A.~von Manteuffel and R.~M. Schabinger, {\it {Quark and gluon form factors to
  four-loop order in QCD: the $N_f^3$ contributions}},  {\em Phys. Rev. D} {\bf
  95} (2017), no.~3 034030, [\href{http://arxiv.org/abs/1611.00795}{{\tt
  arXiv:1611.00795}}].

\bibitem{Lee:2017mip}
R.~N. Lee, A.~V. Smirnov, V.~A. Smirnov, and M.~Steinhauser, {\it {The $n_f^2$
  contributions to fermionic four-loop form factors}},  {\em Phys. Rev. D} {\bf
  96} (2017), no.~1 014008, [\href{http://arxiv.org/abs/1705.06862}{{\tt
  arXiv:1705.06862}}].

\bibitem{Lee:2019zop}
R.~N. Lee, A.~V. Smirnov, V.~A. Smirnov, and M.~Steinhauser, {\it {Four-loop
  quark form factor with quartic fundamental colour factor}},  {\em JHEP} {\bf
  02} (2019) 172, [\href{http://arxiv.org/abs/1901.02898}{{\tt
  arXiv:1901.02898}}].

\bibitem{vonManteuffel:2019gpr}
A.~von Manteuffel and R.~M. Schabinger, {\it {Planar master integrals for
  four-loop form factors}},  {\em JHEP} {\bf 05} (2019) 073,
  [\href{http://arxiv.org/abs/1903.06171}{{\tt arXiv:1903.06171}}].

\bibitem{vonManteuffel:2019wbj}
A.~von Manteuffel and R.~M. Schabinger, {\it {Quark and gluon form factors in
  four loop QCD: The $N_f^2$ and $N_{q\gamma} N_f$ contributions}},  {\em Phys.
  Rev. D} {\bf 99} (2019), no.~9 094014,
  [\href{http://arxiv.org/abs/1902.08208}{{\tt arXiv:1902.08208}}].

\bibitem{vonManteuffel:2020vjv}
A.~von Manteuffel, E.~Panzer, and R.~M. Schabinger, {\it {Cusp and collinear
  anomalous dimensions in four-loop QCD from form factors}},  {\em Phys. Rev.
  Lett.} {\bf 124} (2020), no.~16 162001,
  [\href{http://arxiv.org/abs/2002.04617}{{\tt arXiv:2002.04617}}].

\bibitem{Lee:2021uqq}
R.~N. Lee, A.~von Manteuffel, R.~M. Schabinger, A.~V. Smirnov, V.~A. Smirnov,
  and M.~Steinhauser, {\it {Fermionic corrections to quark and gluon form
  factors in four-loop QCD}},  {\em Phys. Rev. D} {\bf 104} (2021), no.~7
  074008, [\href{http://arxiv.org/abs/2105.11504}{{\tt arXiv:2105.11504}}].

\bibitem{Lee:2022nhh}
R.~N. Lee, A.~von Manteuffel, R.~M. Schabinger, A.~V. Smirnov, V.~A. Smirnov,
  and M.~Steinhauser, {\it {Quark and Gluon Form Factors in Four-Loop QCD}},
  {\em Phys. Rev. Lett.} {\bf 128} (2022), no.~21 212002,
  [\href{http://arxiv.org/abs/2202.04660}{{\tt arXiv:2202.04660}}].

\bibitem{Lee:2021lkc}
R.~N. Lee, A.~von Manteuffel, R.~M. Schabinger, A.~V. Smirnov, V.~A. Smirnov,
  and M.~Steinhauser, {\it {The four-loop $ \mathcal{N} $ = 4 SYM Sudakov form
  factor}},  {\em JHEP} {\bf 01} (2022) 091,
  [\href{http://arxiv.org/abs/2110.13166}{{\tt arXiv:2110.13166}}].

\bibitem{Chakraborty:2022yan}
A.~Chakraborty, T.~Huber, R.~N. Lee, A.~von Manteuffel, R.~M. Schabinger, A.~V.
  Smirnov, V.~A. Smirnov, and M.~Steinhauser, {\it {Hbb vertex at four loops
  and hard matching coefficients in SCET for various currents}},  {\em Phys.
  Rev. D} {\bf 106} (2022), no.~7 074009,
  [\href{http://arxiv.org/abs/2204.02422}{{\tt arXiv:2204.02422}}].

\bibitem{Lee:2023dtc}
R.~N. Lee, A.~von Manteuffel, R.~M. Schabinger, A.~V. Smirnov, V.~A. Smirnov,
  and M.~Steinhauser, {\it {Master integrals for four-loop massless form
  factors}},  {\em Eur. Phys. J. C} {\bf 83} (2023), no.~11 1041,
  [\href{http://arxiv.org/abs/2309.00054}{{\tt arXiv:2309.00054}}].

\bibitem{Larin:1993tq}
S.~A. Larin, {\it {The Renormalization of the axial anomaly in dimensional
  regularization}},  {\em Phys. Lett. B} {\bf 303} (1993) 113--118,
  [\href{http://arxiv.org/abs/hep-ph/9302240}{{\tt hep-ph/9302240}}].

\bibitem{Larin:1991tj}
S.~A. Larin and J.~A.~M. Vermaseren, {\it {The $\alpha_\mathrm{s}^3$
  corrections to the Bjorken sum rule for polarized electroproduction and to
  the Gross-Llewellyn Smith sum rule}},  {\em Phys. Lett. B} {\bf 259} (1991)
  345--352.

\bibitem{Ahmed:2021spj}
T.~Ahmed, L.~Chen, and M.~Czakon, {\it {Renormalization of the flavor-singlet
  axial-vector current and its anomaly in dimensional regularization}},  {\em
  JHEP} {\bf 05} (2021) 087, [\href{http://arxiv.org/abs/2101.09479}{{\tt
  arXiv:2101.09479}}].

\bibitem{Chen:2021gxv}
L.~Chen and M.~Czakon, {\it {Renormalization of the axial current operator in
  dimensional regularization at four-loop in QCD}},  {\em JHEP} {\bf 01} (2022)
  187, [\href{http://arxiv.org/abs/2112.03795}{{\tt arXiv:2112.03795}}].

\bibitem{Chetyrkin:1993hk}
K.~G. Chetyrkin and J.~H. Kuhn, {\it {Neutral current in the heavy top quark
  limit and the renormalization of the singlet axial current}},  {\em Z. Phys.
  C} {\bf 60} (1993) 497--502.

\bibitem{Chetyrkin:1993jm}
K.~G. Chetyrkin and J.~H. Kuhn, {\it {Complete QCD corrections of order
  alpha-s**2 to the Z decay rate}},  {\em Phys. Lett. B} {\bf 308} (1993)
  127--136.

\bibitem{Becher:2009cu}
T.~Becher and M.~Neubert, {\it {Infrared singularities of scattering amplitudes
  in perturbative QCD}},  {\em Phys. Rev. Lett.} {\bf 102} (2009) 162001,
  [\href{http://arxiv.org/abs/0901.0722}{{\tt arXiv:0901.0722}}]. [Erratum:
  Phys.Rev.Lett. 111, 199905 (2013)].

\bibitem{Gardi:2009qi}
E.~Gardi and L.~Magnea, {\it {Factorization constraints for soft anomalous
  dimensions in QCD scattering amplitudes}},  {\em JHEP} {\bf 03} (2009) 079,
  [\href{http://arxiv.org/abs/0901.1091}{{\tt arXiv:0901.1091}}].

\bibitem{Henn:2019swt}
J.~M. Henn, G.~P. Korchemsky, and B.~Mistlberger, {\it {The full four-loop cusp
  anomalous dimension in $\mathcal{N}=4$ super Yang-Mills and QCD}},  {\em
  JHEP} {\bf 04} (2020) 018, [\href{http://arxiv.org/abs/1911.10174}{{\tt
  arXiv:1911.10174}}].

\bibitem{Agarwal:2021zft}
B.~Agarwal, A.~von Manteuffel, E.~Panzer, and R.~M. Schabinger, {\it {Four-loop
  collinear anomalous dimensions in QCD and N=4 super Yang-Mills}},  {\em Phys.
  Lett. B} {\bf 820} (2021) 136503,
  [\href{http://arxiv.org/abs/2102.09725}{{\tt arXiv:2102.09725}}].

\bibitem{Nogueira:1991ex}
P.~Nogueira, {\it {Automatic Feynman graph generation}},  {\em J. Comput.
  Phys.} {\bf 105} (1993) 279--289.

\bibitem{vonManteuffel:2012np}
A.~von Manteuffel and C.~Studerus, {\it {{\tt Reduze 2} - Distributed Feynman
  Integral Reduction}},  \href{http://arxiv.org/abs/1201.4330}{{\tt
  arXiv:1201.4330}}.

\bibitem{Kuipers:2012rf}
J.~Kuipers, T.~Ueda, J.~A.~M. Vermaseren, and J.~Vollinga, {\it {FORM version
  4.0}},  {\em Comput. Phys. Commun.} {\bf 184} (2013) 1453--1467,
  [\href{http://arxiv.org/abs/1203.6543}{{\tt arXiv:1203.6543}}].

\bibitem{Davies:2026cci}
J.~Davies, T.~Kaneko, C.~Marinissen, T.~Ueda, and J.~A.~M. Vermaseren, {\it
  {FORM Version 5.0}},  \href{http://arxiv.org/abs/2601.19982}{{\tt
  arXiv:2601.19982}}.

\bibitem{vanRitbergen:1998pn}
T.~van Ritbergen, A.~N. Schellekens, and J.~A.~M. Vermaseren, {\it {Group
  theory factors for Feynman diagrams}},  {\em Int. J. Mod. Phys. A} {\bf 14}
  (1999) 41--96, [\href{http://arxiv.org/abs/hep-ph/9802376}{{\tt
  hep-ph/9802376}}].

\bibitem{Heller:2021qkz}
M.~Heller and A.~von Manteuffel, {\it {MultivariateApart: Generalized partial
  fractions}},  {\em Comput. Phys. Commun.} {\bf 271} (2022) 108174,
  [\href{http://arxiv.org/abs/2101.08283}{{\tt arXiv:2101.08283}}].

\bibitem{Binosi:2003yf}
D.~Binosi and L.~Theussl, {\it {JaxoDraw: A Graphical user interface for
  drawing Feynman diagrams}},  {\em Comput. Phys. Commun.} {\bf 161} (2004)
  76--86, [\href{http://arxiv.org/abs/hep-ph/0309015}{{\tt hep-ph/0309015}}].

\bibitem{Vermaseren:1994je}
J.~A.~M. Vermaseren, {\it {Axodraw}},  {\em Comput. Phys. Commun.} {\bf 83}
  (1994) 45--58.

\end{thebibliography}\endgroup
 
\end{document}